%% file: main.tex
\PassOptionsToClass{balance=false}{acmart}
\documentclass[sigconf,screen,nonacm]{acmart}
\setcopyright{none}
\usepackage{balance}
\usepackage{tikz}
\usepackage{pgfplots}
\input{figures/style}

\input{data/lanes}

\newcommand{\ceildiv}[2]{\left\lceil\frac{#1}{#2}\right\rceil}
\newcommand{\ind}[1]{\mathbf{1}[#1]}
\newcommand{\wideRef}[2]{\ref{#1}}
\begin{document}
\title[WIDE \quad Bit-Parallel In-Memory Computing for LLM Decoding]{WIDE: Distributed In-Cache Decompression\texorpdfstring{\\}{ }with Bit-Parallel In-Memory Computing\texorpdfstring{\\}{ }for High-Bandwidth Weight Delivery in LLM Decoding}
\author{Yufei Liu}
\email{yufei_liu_research@outlook.com}
\renewcommand{\shortauthors}{Yufei Liu}
\hypersetup{pdfcontactemail={yufei\_liu\_research@outlook.com}}
\ifdefined\pdfinfo\pdfinfo{/Author (Yufei Liu)}\fi

\input{sections/abstract}
\begin{teaserfigure}
  \centering
  \input{figures/system}
\end{teaserfigure}
\maketitle
\input{sections/introduction}
\input{sections/motivation}
\begin{figure*}[t]
  \centering
  \input{figures/bitpair}
\end{figure*}
\input{sections/reconstruction}
\input{sections/delivery}
\input{sections/provisioning}
\input{sections/methodology}
\input{sections/evaluation}
\input{sections/related}
\setlength{\bibsep}{2pt plus 1pt minus 2pt}
\input{sections/conclusion}
\AddToHookNext{shipout/after}{\balance}
\begin{acks}
OpenAI Codex assisted with drafting and editing the manuscript,
writing and debugging experimental code, generating figures, and
checking results against archived simulation and synthesis records.
\end{acks}
\bibliographystyle{ACM-Reference-Format}
\bibliography{refs}
\end{document}

%% file: figures/style.tex
\usetikzlibrary{arrows.meta,calc,patterns,decorations.pathreplacing}
\pgfplotsset{compat=1.18}
\definecolor{Ink}{HTML}{191919}
\definecolor{Slate}{HTML}{353739}
\definecolor{Rule}{HTML}{787B7E}
\definecolor{Light}{HTML}{CCCFD1}
\definecolor{Fog}{HTML}{F6F6F5}
\definecolor{Czero}{HTML}{284E7A}
\definecolor{Zone}{HTML}{DEE9F3}
\definecolor{Cone}{HTML}{9C4E15}
\definecolor{Ztwo}{HTML}{F8E7D7}
\definecolor{Pin}{HTML}{285F46}
\definecolor{Mint}{HTML}{E3EFE7}
\newcommand{\dfont}{\normalfont\rmfamily\fontsize{9}{10.2}\selectfont}
\newcommand{\dnote}{\normalfont\rmfamily\fontsize{8.25}{9.4}\selectfont}
\newcommand{\dhead}{\normalfont\rmfamily\bfseries\fontsize{9}{10.2}\selectfont}
\tikzset{
 dc/.style={x=1pt,y=-1pt,color=Ink,font=\dfont,line width=.49pt,
   line cap=butt,line join=miter,inner sep=0pt,outer sep=0pt,
   >={Latex[length=3.8pt,width=3.4pt]}},
 titleD/.style={anchor=west,font=\dhead},
 noteD/.style={font=\dnote},
 wire/.style={->,line width=.61pt},
 trunk/.style={->,line width=.86pt,>={Latex[length=4.3pt,width=4.2pt]}},
 hatchD/.style={pattern=north east lines,pattern color=Rule!63},
 faintD/.style={color=Slate,font=\dnote},
}
\newcommand{\dgrid}[4]{%
 \fill[#2] (0,0) rectangle (#3,#4);
 \foreach \a in {1,...,7}
   \draw[#1!34,line width=.28pt] (\a*#3/8,0)--++(0,#4);
 \foreach \a in {1,2,3}
   \draw[#1!34,line width=.28pt] (0,\a*#4/4)--++(#3,0);
 \draw[#1] (0,0) rectangle (#3,#4);}

%% file: data/lanes.tex
\def\dcAiii{137}
\def\dcBiii{92}

%% file: sections/abstract.tex
\begin{abstract}
Compressed weights reduce DRAM traffic in LLM decoding.
The array still needs 64 weights per cycle to keep 1,024 MACs
busy when each weight serves 16 requests. In two-codebook
AQLM, a pair of 8-bit indices specifies the operands for eight
additions in the SRAM holding the codebooks.

We present WIDE, a distributed decompressor that uses
bit-parallel digital compute-in-memory (DCIM) in the last-level
cache of a heterogeneous system. WIDE aligns operands at
installation. Independent column selection and joint sensing
initiate eight additions per lane in one access. Four bank
groups feed two array inputs that share activations.
With continuous grants and a ready consumer, the three-stage
RTL pipeline sustains 64 FP16 weights per cycle.

Wider delivery can reduce the number of requests that reuse
each weight. Our parallelism--reuse model predicts when
faster passes offset the extra traversals of compressed indices.
At batch 16 with 1,024-row tiles and
320 bits/cycle, raising the effective MAC budget from 384
to 512 to 1,024 favors eight, four and then eight lanes.
With 1,024 MACs and 64\,GB/s, all four models reach at least
$1.5\times$ the projection throughput of Vortex Auto at 36
of 61 batch sizes. At batch 16, projection speedups of
$1.860$--$1.870\times$ translate to $1.188$--$1.716\times$
step throughput and 4.68--13.10\% lower step energy with
independent FP16 attention histories.
\end{abstract}
\keywords{heterogeneous computing, bit-parallel digital compute-in-memory,
in-cache decompression, AQLM, weight bandwidth, LLM decoding}

%% file: figures/system.tex
\input{figures/art/system}
\caption{WIDE at batch 16. The dashed path installs codebooks $A$ and $B$ once per projection.
Each index pair selects two resident codewords and starts eight bit-parallel additions in SRAM.
Four bank groups feed two output rows to the accelerator, which applies the scales and shares activations across both rows.}
\Description{Eight pairs of indices from DRAM address paired SRAM arrays in eight DCIM lanes.
The lanes reconstruct 32 weights for row 2674 and 32 for row 2679 from 128 index bits.
Two FP16 scales and the activations go to the matrix accelerator.}
\label{fig:system}

%% file: figures/art/system.tex
\begin{tikzpicture}[dc]
\path[use as bounding box] (0,0) rectangle (500,137);
\definecolor{Frame}{HTML}{30393D}
\definecolor{Rim}{HTML}{606D71}
\definecolor{Pad}{HTML}{CDB885}
\definecolor{Cell}{HTML}{417661}
\definecolor{Trace}{HTML}{C7DFCF}
\foreach \a/\b/\t/\s in {0/144/DRAM/Compressed weights,151/295/WIDE in LLC SRAM/8 DCIM lanes,302/500/Matrix accelerator/1{,}024 MACs}{
  \node[titleD] at (\a,5) {\t};
  \node[anchor=east,faintD] at (\b,5) {\s};
  \draw[Rule,line width=.45pt] (\a,13)--(\b,13);}
\newcommand{\wiPackage}[2]{%
  \fill[Ink] (0,2.3) rectangle (#1,#2+2.3);
  \filldraw[fill=Frame,draw=Ink] (0,0) rectangle (#1,#2);
  \draw[Rim,line width=.65pt] (.6,#2+1.3)--(#1-.5,#2+1.3);
  \draw[Pad] (1.6,1.6) rectangle (#1-1.6,#2-1.6);
  \draw[Rim] (2.8,2.8) rectangle (#1-2.8,#2-2.8);}
\begin{scope}[shift={(1,40)},x=1pt,y=1pt,cm={1,.17,.45,-.82,(0,0)}]
  \wiPackage{54}{60}
  \foreach \i in {0,...,12}{
    \fill[Pad] (3.8+3.6*\i,54.5) rectangle ++(2.9,4.7);
    \draw[Pad] (5.25+3.6*\i,55)--++(0,-2.6);}
  \foreach \j in {0,1}\foreach \i in {0,1}{
    \begin{scope}[shift={(4.9+22.9*\i,4.4+24.1*\j)}]
      \fill[Ink] (-.7,1.5) rectangle (20,23.2);
      \filldraw[draw=Rim,fill=Slate!40!Ink] (0,0) rectangle (20.8,21.4);
      \fill[Pad] (2.1,2.1) circle (.95pt);
      \foreach \k in {0,...,4}{
        \fill[Rim] (2.2+3.38*\k,4.5) rectangle ++(2.8,14.5);
        \fill[Light!70!Rim] (2.2+3.38*\k,4.5) rectangle ++(2.8,1.2);
        \draw[Light!80!Rim,line width=.3pt] (2.7+3.38*\k,4.5)--++(0,14.5);}
      \draw[Frame,thick] (2.1,11.8)--(19,11.8);
    \end{scope}}
\end{scope}
\draw[Slate,wire,dash pattern=on 2.2pt off 1.6pt] (40,33)--(40,24)--(151,24);
\node[fill=white,inner xsep=3pt,noteD] at (94,24) {Install $A$ and $B$};
\draw[trunk] (69,65)--(151,65);
\node[font=\dhead] at (111,55) {128 index bits};
\node[noteD] at (111,74) {8 pairs $(a,b)$};
\draw[wire] (46,83)--(46,127)--(384,127)--(384,110);
\node[fill=white,inner xsep=3pt] at (111,127) {32 scale bits};
\node[fill=white,inner xsep=3pt,noteD] at (223,127) {One FP16 scale per K32};
\begin{scope}[shift={(151,18)}]
  \wiPackage{144}{92}
  \foreach \g in {0,...,3}{
    \begin{scope}[shift={(5+34*\g,0)}]
      \node[font=\dnote\bfseries,white] at (16,10) {G\g};
      \foreach \r/\tone/\tint in {0/Czero/Zone,1/Cone/Ztwo}{
        \begin{scope}[shift={(0,18+37*\r)}]
          \fill[Cell!60!black] (0,0) rectangle (32,32);
          \draw[Trace] (.4,.4) rectangle (31.6,31.6);
          \foreach \x/\t in {2/A,18/B}{
            \fill[Cell] (\x,2) rectangle ++(12,18);
            \foreach \i in {1,...,5}
              \draw[Trace!66!Cell,line width=.3pt] (\x+2*\i,2)--++(0,18);
            \draw[Trace,line width=.55pt] (\x,5)--++(12,0);
            \node[fill=Cell!78!black,text=white,inner sep=.65pt,noteD] at (\x+6,12) {$\t$};
          }
          \draw[Trace] (8,19)--(8,21)--(24,21)--(24,19);
          \draw[Trace] (16,21)--(16,24);
          \fill[\tint] (2,23) rectangle (30,31);
          \node[\tone,font=\dnote\bfseries] at (16,27) {8 sums};
        \end{scope}}
      \ifnum\g<3 \draw[Rim] (33,5)--(33,87);\fi
    \end{scope}}
\end{scope}
\foreach \y/\tone/\tint/\row in {52/Czero/Zone/2674,89/Cone/Ztwo/2679}{
  \node[\tone,font=\dhead] at (335,\y-13) {Row \row};
  \filldraw[draw=\tone,fill=\tint,line width=.7pt] (295,\y-4)--(366,\y-4)--(366,\y-6.4)--(374,\y)--(366,\y+6.4)--(366,\y+4)--(295,\y+4)--cycle;
  \foreach \z in {-2,0,2} \draw[\tone!85,line width=.35pt] (295,\y+\z)--(366,\y+\z);
  \node[noteD,\tone] at (335,\y+12) {K32 $\cdot$ 512 bits};
}
\node[noteD] at (335,112) {1,024 bits total};
\begin{scope}[shift={(375,29)}]
  \wiPackage{100}{81}
  \fill[Fog] (4.5,4.5) rectangle (15.5,76.5);
  \foreach \r/\tone/\tint in {0/Czero/Zone,1/Cone/Ztwo}{
    \begin{scope}[shift={(19,5+37*\r)}]
      \fill[\tone!85!Ink] (0,0) rectangle (76,34);
      \foreach \i in {0,...,9}\foreach \j in {0,...,4}{
        \fill[\tone!62!\tint] (1+7.45*\i,1+6.5*\j) rectangle ++(6.25,5.3);
        \fill[\tone!92!\tint] (2.1+7.45*\i,2+6.5*\j) rectangle ++(4.2,3.4);
        \draw[\tint!75!\tone,line width=.42pt] (1+7.45*\i,6.3+6.5*\j)--++(0,-5.3)--++(6.25,0);}
      \node[font=\dhead,fill=\tint,inner xsep=3.4pt,inner ysep=2pt] at (38,17) {$16\times32$ MACs};
      \node[font=\dhead] at (-9,18) {$\times$};
    \end{scope}}
\end{scope}
\node[noteD] at (385,22) {Scale};
\draw[trunk] (491,127)--(491,52)--(475,52);
\draw[trunk] (491,89)--(475,89);
\fill[Ink] (491,89) circle (1.4pt);
\node[anchor=east,noteD] at (487,127) {Shared activations};
\end{tikzpicture}

%% file: sections/introduction.tex
\section{Introduction}
\label{sec:intro}

Weight compression reduces the DRAM traffic that often limits
LLM decoding~\cite{splitwise,flute,gptq,awq}. In the two-codebook
AQLM configuration we study~\cite{aqlm}, two index bytes from
DRAM expand to eight FP16 weights on chip. At batch 16 (B16),
each weight serves 16 requests. Keeping 1,024 multiply--accumulate
units (MACs) busy therefore requires 64 weights, or eight
reconstructed vectors, per cycle.

Each vector $\mathbf{A}[a]+\mathbf{B}[b]$ requires two lookups
and one addition. Vortex's lookup-first (LUF) path~\cite{vortex}
replicates codebooks for parallel lookups. It retrieves two
full codewords and adds them before matrix multiplication
(Figure~\ref{fig:fusion}a). The adder is the sole consumer
of both vectors, creating an opportunity for operator fusion.
\emph{Can the SRAM start the addition as it selects the codewords?}

The compressed indices are already the operand addresses
for a vector addition. The codebooks can stay resident
throughout a projection, and each weight block can be
reconstructed independently. This independence matches the
spatial parallelism of banked SRAM. Starting addition where
the codewords reside lets independently addressed banks
reconstruct different blocks in parallel.

We use this insight in \textbf{WIDE} (Weight delivery via
In-cache Decompression Engines), a distributed bit-parallel
digital compute-in-memory (DCIM) architecture in the last-level
cache of a heterogeneous system (Figure~\ref{fig:system}).

WIDE's \emph{lookup--addition fusion} combines both lookups
and the first step of bit-parallel addition in one SRAM
access (Figure~\ref{fig:fusion}b). Joint sensing identifies
which bit pairs generate or kill a carry. Local column logic
completes the sum without a separate readout of either codeword.

Within a vector, WIDE pairs bits of equal significance
despite differing FP16 exponents and physical columns.
It aligns both codebooks on a common 24-bit fixed-point grid
at installation. At run time the arrays select columns
independently and sense all $8\times24$ bit pairs together.

Across vectors, each lane has its own copy of both codebooks.
Two lanes can select the same entry without sharing a read
port. Only the first stage occupies the arrays. Each lane can
accept new indices while two more stages convert earlier sums
to FP16.

Four bank groups of two lanes deliver 32 weights per row for
two rows each cycle. The accelerator scales the weights
and shares activations across rows.

\input{figures/fusion}

\emph{When do 64 weights per cycle beat 32?} Moving from
four lanes to eight reserves 64\,KiB more SRAM for codebooks,
leaving less room for tiles. Splitting the same MACs across
two rows can reduce reuse across requests and force another
pass over the indices. Section~\wideRef{sec:provisioning}{5}
weighs the speedup per pass against this loss of reuse.

\emph{More MACs can favor fewer lanes.} At B16 with
1,024-row tiles and 320 bits/cycle, all four models run fastest with
eight lanes at 384 effective MACs, four at 512 and eight
again at 1,024.

\begin{itemize}
\item \textbf{Lookup--addition fusion.}
Each bit-parallel DCIM lane starts eight additions per
cycle by jointly sensing two indexed codewords.
Offline checks of every index pair across 1,288 projections
match the unscaled FP16 reference bit for bit
(Section~\wideRef{sec:reconstruction}{3}).
\item \textbf{Distributed delivery.}
Each of four bank groups supplies eight weights to each
array input. An offline schedule fixes each weight's
destination through accumulation.
Only completed outputs require reordering
(Section~\wideRef{sec:delivery}{4}).
\item \textbf{A parallelism--reuse model.}
We compare the speedup per pass with the increase in
pass count as fewer requests share each weight. We include
transfer costs to select four or eight lanes, then derive
the bank grant rate needed to beat Vortex Auto
(Sections~\wideRef{sec:provisioning}{5}
and~\wideRef{sec:prediction}{7.3}).
\end{itemize}

The RTL delivers 64 weights per cycle after fill. Counting
installation, input stalls and writeback, the Llama~2 7B
projections at B16 use 55.97 weight positions per cycle
versus 30.10 for Vortex Auto~\cite{vortex}. Effective MAC
utilization rises from 47.03\% to 87.45\%.

With 1,024 MACs and 64\,GB/s, all four models achieve
$1.860$--$1.870\times$ the projection throughput of Vortex
Auto at B16 and $2.043$--$2.053\times$ at B48.
Including independent FP16 attention histories, WIDE
accelerates decoding on all four models at 39 of 61
tested sizes and reduces step energy at 37
(Sections~\wideRef{sec:method}{6}--\wideRef{sec:evaluation}{7}).

%% file: figures/fusion.tex
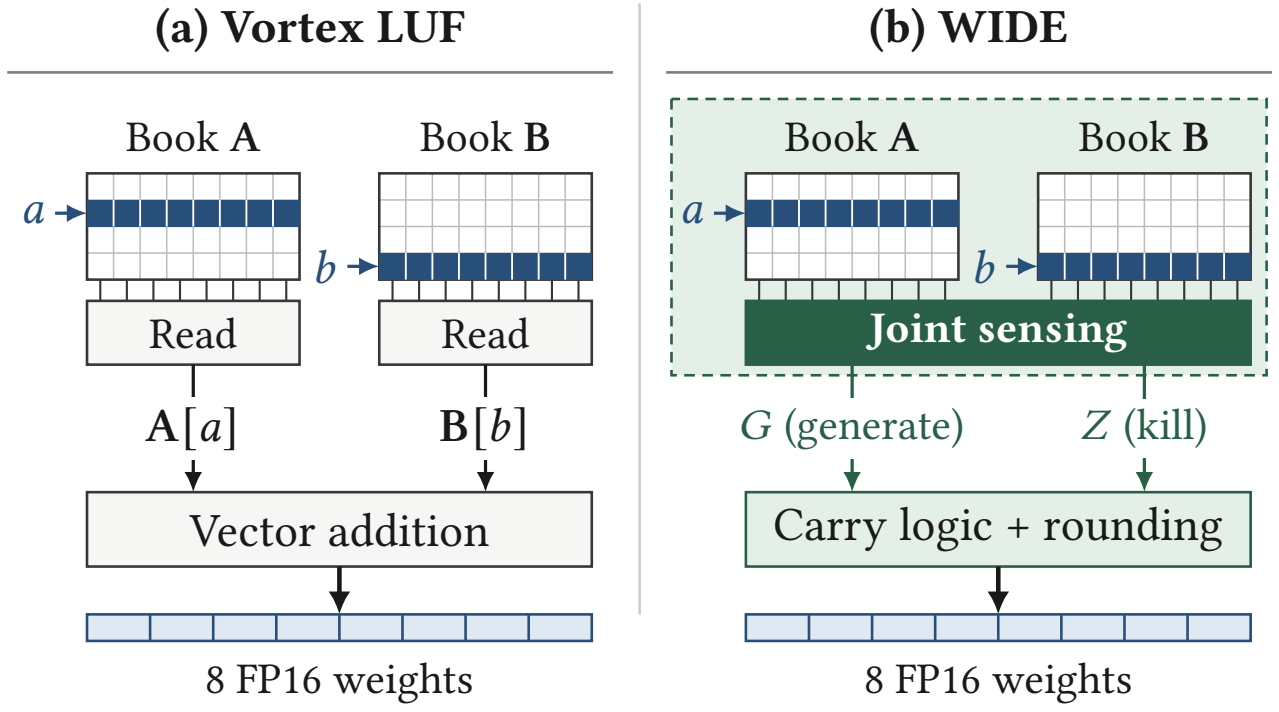
\begin{figure}[t]
\centering
\input{figures/art/fusion}
\caption{Lookup--addition fusion for one AQLM index pair.
(a) Vortex LUF~\cite{vortex} reads two FP16 vectors and adds them.
(b) WIDE selects two prealigned entries and returns carry-generate
and carry-kill signals in the same SRAM access.}
\Description{The same indices a and b select one entry from each
codebook. Vortex passes two vectors to an adder. WIDE pairs the
selected bits in SRAM and passes their carry information to local
logic. Both paths produce eight FP16 weights before scaling.}
\label{fig:fusion}
\end{figure}

%% file: figures/art/fusion.tex
\begin{tikzpicture}[dc]
\path[use as bounding box] (0,0) rectangle (238,132);
\draw[Light] (119,0)--(119,115);
\foreach \offset/\iswide/\heading in
  {0/0/{(a) Vortex LUF},124/1/{(b) WIDE}}{
  \begin{scope}[shift={(\offset,0)}]
    \node[font=\dhead] at (57,5) {\heading};
    \draw[Rule] (0,13)--(114,13);
    \ifnum\iswide=1
      \filldraw[fill=Mint,draw=Pin,dash pattern=on 2pt off 1.4pt]
        (1,18) rectangle (113,70);
    \fi
    \foreach \xx/\book/\idx/\row in {0/A/a/1,55/B/b/3}{
      \begin{scope}[shift={(\xx,0)}]
        \node[noteD] at (35,25) {Book $\mathbf{\book}$};
        \begin{scope}[shift={(15,32)}]
          \dgrid{Slate}{white}{40}{20}
          \fill[Czero] (0,\row*5) rectangle ++(40,5);
          \foreach \i in {1,...,7}
            \draw[white,line width=.35pt] (5*\i,\row*5)--++(0,5);
          \node[Czero] at (-10,\row*5+2.5) {$\idx$};
          \draw[wire,Czero] (-6,\row*5+2.5)--(0,\row*5+2.5);
        \end{scope}
        \foreach \i in {0,...,7}
          \draw[Slate,line width=.4pt] (17.5+5*\i,52)--++(0,4);
        \ifnum\iswide=0
          \filldraw[fill=Fog,draw=Slate] (15,56) rectangle (55,68);
          \node[noteD] at (35,62) {Read};
          \draw[wire] (35,68)--(35,92);
          \node[fill=white,inner ysep=1.8pt] at (35,80)
            {$\mathbf{\book}[\idx]$};
        \fi
      \end{scope}
    }
    \ifnum\iswide=0
      \filldraw[fill=Fog,draw=Slate] (15,92) rectangle (110,106);
      \node at (62.5,99) {Vector addition};
    \else
      \filldraw[fill=Pin,draw=Pin] (15,56) rectangle (110,68);
      \node[white,font=\dnote\bfseries] at (62.5,62) {Joint sensing};
      \foreach \xx/\signal/\carryname in {35/G/generate,90/Z/kill}{
        \draw[wire,Pin] (\xx,68)--(\xx,92);
        \node[fill=white,inner ysep=1.8pt,noteD,text=Pin] at (\xx,80)
          {$\signal$ (\carryname)};
      }
      \filldraw[fill=Mint,draw=Pin] (15,92) rectangle (110,106);
      \node at (62.5,99) {Carry logic + rounding};
    \fi
    \draw[trunk] (62.5,106)--(62.5,115);
    \filldraw[draw=Czero,fill=Zone] (15,115) rectangle (110,120);
    \foreach \i in {1,...,7}
      \draw[Czero] (15+95*\i/8,115)--++(0,5);
    \node[noteD] at (62.5,128) {8 FP16 weights};
  \end{scope}
}
\end{tikzpicture}

%% file: sections/motivation.tex
\section{Where Weight Delivery Becomes the Bottleneck}
\label{sec:motivation}

\subsection{From two indices to eight weights}

In $Y=XW^\mathsf{T}$, rows of $X$ are requests and rows of
$W$ define output features. A \emph{K8} spans eight consecutive
positions along the reduction dimension $K$. Four adjacent
K8s form a \emph{K32}.

In $2\times8$ additive quantization for language models
(AQLM)~\cite{aqlm}, two 8-bit indices $a_{nq}, b_{nq}$ encode
K8 block $q$ of output row $n$. Each selects one of 256
FP16 vectors from its codebook. For $0\le j<8$,
\[
 \widehat W_{n,8q+j} =
 \mathrm{RN}_{16}\!\left(
 \mathbf{A}[a_{nq},j] + \mathbf{B}[b_{nq},j]\right).
\]
Here $\mathrm{RN}_{16}$ rounds to binary16 with ties to even.
The accelerator applies the row scale before multiplication.

\paragraph{One packet.}
Rows 2674 and 2679 of a Llama~2 7B down projection
at coordinates 6720--6751 need eight index pairs. A
packet carries 128 index bits and two 16-bit scales.
WIDE expands the indices into 1,024 weight bits and
forwards both scales. Section~\wideRef{sec:provisioning}{5}
sizes the link including scales, activations, installation
and writeback.

\subsection{Where the two codewords meet}

Vortex~\cite{vortex} offers two forms of reuse. Its multiply-first
path (MUF) tabulates dot products $x^\mathsf{T}\mathbf{A}[a]$
for each codeword and activation slice $x$. Many output rows
share a product even at B1. A different $x$ requires new products.

The lookup-first path (LUF) retrieves and adds two vectors
before matrix multiplication. All requests share the sum.
LUF and WIDE both replicate codebooks for concurrent lookups.
They differ in where the operands first meet.

For the packet above, lane 2 receives addresses
$\dcAiii$ and $\dcBiii$. The two SRAM arrays select
different rows and different column positions. Connecting
the same physical column on both sides would pair the
wrong bits. WIDE selects the columns independently, then
jointly senses the bits of equal significance. This ordering
lets WIDE apply bit-parallel SRAM addition~\cite{lee} to
any pair of entries in the installed codebooks.
Section~\wideRef{sec:reconstruction}{3} follows one carry
across a word boundary in this example.

\subsection{Matching delivery to array capacity}

For request $r$, the same 32 activations contribute to
$Y_{r,2674}$ and $Y_{r,2679}$. Two K32 inputs can therefore
update both outputs for all 16 requests with a single
activation load, using $2\times16\times32=1{,}024$ MACs.

The distinction matters even with ample lookup bandwidth.
In the released Vortex simulator~\cite{vortex}, the B16 Llama~2
7B projections take 215.17 million cycles at 64\,GB/s.
Reducing the modeled 16-bit lookup ports from 160 to 62
leaves that time unchanged. Lookup overlaps a longer array
schedule. The 160 ports permit up to 80 operand pairs per
cycle. The array accepts one K32 of sums per cycle. WIDE
supplies two.

One bank group must supply offsets 16--23 for both rows
in one cycle, even if both select the same codeword.
Borrowing capacity would require cross-group routing.
Section~\wideRef{sec:delivery}{4} follows both rows to writeback.

Four lanes fill one K32 input. Eight fill both. How many
requests can still share each weight? The parallelism--reuse
model in Section~\wideRef{sec:provisioning}{5} uses this count
to choose the delivery width.

%% file: figures/bitpair.tex
\input{figures/art/packing}
\caption{One addition in lane 2. (a) Independent column phases bring together the two bits of significance 15.
The gates specify the joint sensing function. (b) Each operand spans three 64-bit words. (c) Both selected
bits are one, so the middle byte sends a carry across the M0--M1 boundary. The three bytes evaluate in parallel.}
\Description{A selects column 253 of row 34 and B selects column 252 of row 23.
The signed sum is minus 106656. Rounding yields the FP16 bit pattern 9E82.}
\label{fig:bitpair}

%% file: figures/art/packing.tex
\begin{tikzpicture}[dc]
\path[use as bounding box] (0,0) rectangle (500,180);
\node[titleD] at (0,5) {(a) Lane 2, bit 63 of M0};
\draw[Light] (183,0)--(183,180);
\foreach \xx/\side/\idx/\r/\ph/\sel/\operand in
 {0/A/137/34/1/2/u,92/B/92/23/0/1/v}{
 \begin{scope}[shift={(\xx,0)}]
  \node[anchor=west,font=\dfont\bfseries] at (1,19) {$x_{\side}=\idx$};
  \node[anchor=east,noteD,Slate] at (84,19) {Row \r};
  \begin{scope}[shift={(1,37)}]
   \fill[Fog] (0,0) rectangle (83,32);
   \fill[Zone] (0,8*\sel) rectangle ++(83,8);
   \fill[Mint] (20.75*\ph,0) rectangle ++(20.75,32);
   \foreach \j/\col in {0/252,1/253,2/254,3/255}{
    \begin{scope}[shift={(20.75*\j,0)}]
     \ifnum\j=\ph
      \node[text=Pin,font=\dnote\bfseries] at (10.375,-6) {\col};
     \else
      \node[faintD] at (10.375,-6) {\col};
     \fi
     \draw[Rule,line width=.4pt] (10.375,0)--++(0,36);
     \foreach \ry in {4,12,20,28}{
      \filldraw[fill=white,draw=Rule,line width=.38pt] (7,\ry-2.4) rectangle (13.75,\ry+2.4);}
    \end{scope}
   }
   \draw[Slate] (0,0) rectangle (83,32);
   \draw[Czero,line width=.85pt] (-1,8*\sel+4)--(83,8*\sel+4);
   \draw[Pin,line width=1.15pt] (20.75*\ph+10.375,0)--(20.75*\ph+10.375,36);
   \fill[Pin] (20.75*\ph+4,8*\sel-1.1) rectangle ++(12.75,10.2);
   \node[font=\dfont\bfseries,text=white] at (20.75*\ph+10.375,8*\sel+4) {1};
   \filldraw[fill=Zone,draw=Czero] (0,36)--(83,36)--(75,48)--(8,48)--cycle;
   \node[Czero] at (41.5,42) {Phase \ph};
  \end{scope}
  \draw[wire,Pin] (42.5,85)--(42.5,100);
  \node[anchor=west,Pin] at (47,92) {$\operand_{15}=1$};
 \end{scope}
}
\draw[Rule,dashed] (0,101) rectangle (177,162);
\node[fill=white,inner xsep=3pt,text=Slate,noteD] at (88,101) {Joint sensing};
\draw (42.5,99.5)--(42.5,112)--(105,112)--(105,127);
\draw (134.5,99.5)--(134.5,120)--(57,120)--(57,127);
\draw (42.5,112)--(42.5,127) (119.5,120)--(119.5,127);
\fill (42.5,112) circle (1.4pt) (119.5,120) circle (1.4pt);
\draw[white,line width=2.5pt] (105,117)--(105,123);
\draw (105,116)--(105,124);
\draw[fill=Fog] (36,127)--(63.5,127)--(63.5,133)
  arc[start angle=0,end angle=-180,radius=13.75pt] --cycle;
\draw[fill=Fog] (98.5,125) .. controls (106,129.5) and (118,129.5)..(126,125)
 .. controls (126,137) and (120,142)..(112.25,147)
 .. controls (104,142) and (98.5,137)..(98.5,125);
\draw[fill=white] (112.25,149) circle (2pt);
\node[font=\dnote\bfseries] at (49.75,135) {AND};
\node[font=\dnote\bfseries] at (112.25,135) {OR};
\draw[wire] (49.75,147)--(49.75,167);
\draw[wire] (112.25,151)--(112.25,167);
\node[Pin,font=\dhead] at (49.75,174) {$G_{15}=1$};
\node at (112.25,174) {$Z_{15}=0$};

\begin{scope}[shift={(194,0)}]
\node[titleD] at (0,5) {(b) Three reads per side};
\node[anchor=east,faintD] at (306,5) {24 bits per component};
\foreach \i in {0,1,2,3}{
 \draw[Slate] (76*\i+2,30)--++(0,-3)--++(72,0)--++(0,3);
 \node[Slate] at (76*\i+38,20) {M\i\ \ 64 b};
}
\foreach \i in {0,...,7}{
 \filldraw[fill=Fog,draw=Rule] (28.5*\i,33) rectangle ++(28.5,17);
 \node at (28.5*\i+14.25,41.5) {\i};
}
\foreach \i in {2,5}{
 \filldraw[fill=Zone,draw=Czero] (28.5*\i,33) rectangle ++(28.5,17);
 \node[Czero,font=\dfont\bfseries] at (28.5*\i+5+2.5*\i,41.5) {\i};
}
\fill[hatchD] (228,33) rectangle (304,50);
\draw[Rule] (228,33) rectangle (304,50);
\node[fill=white,inner sep=1.2pt,text=Slate,noteD] at (266,41.5) {Gated};
\foreach \i in {1,...,23} \draw[Slate] (9.5*\i,47.5)--++(0,2.5);
\foreach \i/\b in {0/0,1/64,2/128,3/192}{
 \draw[Ink,densely dashed,line width=.75pt] (76*\i,31)--++(0,23);
 \node[noteD] at (76*\i+1,61) {\b};
}
\node[anchor=east,Slate,noteD] at (304,61) {Bit offset};
\draw[Czero,line width=1pt] (57,52)--(57,55)--(85.5,55)--(85.5,52);
\draw[wire,Czero] (57,55)--(38,55)--(38,68);
\node[anchor=west,font=\dhead,Ink] at (0,76) {(c) Component 2};
\node[anchor=east,Slate] at (304,76) {One stage, low byte on left};
\foreach \x/\m/\bits/\a/\b/\s in {79/M0/7:0/60/00/60,162/M0/15:8/BC/A3/5F,245/M1/23:16/FF/FE/FE}{
 \begin{scope}[shift={(\x,0)}]
  \node[font=\dnote,Slate] at (0,91) {\m\ \ [\bits]};
  \filldraw[fill=Zone,draw=Czero] (-29,99) rectangle (29,136);
  \node at (0,108) {$\mathtt{\a}+\mathtt{\b}$};
  \draw[Czero!65] (-22,116)--(22,116);
  \node[Ink,font=\dfont] at (0,126) {$\mathtt{\s}$};
 \end{scope}
}
\node[anchor=west,noteD] at (0,108) {Hex inputs};
\node[anchor=west,noteD] at (0,126) {Sum};
\draw[trunk] (108,118)--(133,118);
\draw[trunk,Pin] (191,118)--(216,118);
\node[font=\dnote] at (120.5,107) {$c_8{=}0$};
\node[Pin,font=\dnote] at (203.5,107) {$c_{16}{=}1$};
\draw[Pin,densely dashed] (203.5,86)--(203.5,100) (203.5,123)--(203.5,140);
\draw[Rule] (50,141)--(50,144)--(274,144)--(274,141);
\draw[wire] (162,144)--(162,151);
\path (0,153) rectangle (305,177);
\draw[Rule,line width=.44pt] (0,155)--(305,155) (0,175)--(305,175);
\node at (153,165) {Signed sum \textbf{$-106{,}656$}\quad$\longrightarrow$\quad Round to FP16\quad$\longrightarrow$\quad \texttt{0x9E82}};
\end{scope}
\end{tikzpicture}

%% file: sections/reconstruction.tex
\section{Index-Driven Bit-Parallel Reconstruction in SRAM}
\label{sec:reconstruction}

Consider the K8 at offsets 16--23 of row 2674 in
Section~\wideRef{sec:motivation}{2}. One \emph{lane} accepts the two
addresses for this K8 and returns eight unscaled binary16
weights. To start a new addition each cycle, it must align
both the physical columns and the numerical significance
of the selected bits in a single access. WIDE fixes the
numerical alignment at installation and selects the columns
on each access.

\subsection{Independent addresses, fixed bit pairs}

A lane has two local arrays, one per codebook. Each side comprises
four single-port $256\times64$ macros that share an address within
that side. In the functional macro model an address $x$ selects
row $\lfloor x/4\rfloor$ and column phase $x\bmod 4$. Bit $u$ of
the selected word comes from physical column $4u+(x\bmod 4)$.
The two sides select their columns independently and then pair
their selected bits by significance. This requires a joint sensing
interface between adjacent arrays. The two addresses can differ
in both row and phase.

Figure~\ref{fig:bitpair} follows component 2 of this K8.
Lane 2 receives physical addresses
137 and 92. They select rows 34 and 23 and phases 1 and 0.
For bit 63 of the first word, the pair comes from columns
253 and 252. Selecting a common physical column on both sides
would give the wrong operand. Performing the pairing after local
selection also removes the need to copy the selected codewords
to temporary compute rows.

\subsection{Choosing a representation at word granularity}

Raw binary16 operands would require exponent alignment before
adding their significands. We move alignment to installation.
Every finite binary16 value is an integer multiple of $2^{-24}$.
For component $j$, the installer searches for one integer $d_j$
that makes both of the following fit in signed 24-bit fields
for all entries of their respective books.
\begin{align}
 U_{aj} &= 2^{24} A_{aj}+d_j, &
 V_{bj} &= 2^{24} B_{bj}-d_j .
 \label{eq:install}
\end{align}
The installer intersects the bounds on $d_j$ from the minimum
and maximum of each table column and picks the feasible value
closest to zero. The offsets cancel for \emph{every} index pair.
The lane therefore adds two signed integers exactly in 25 bits
and rounds the rescaled sum once. This preserves each logical
codebook and its index choices. Installation rejects an empty
interval and any pair of columns in which both sides can select
negative zero, since integer zero loses its sign.

\input{figures/pipe}
\paragraph{Minimum reads per codeword.}
A 64-bit macro delivers a whole word. Dropping from three words
per side to two requires fitting eight fields into 128 bits.
Across 1,288 projections in Llama~2 7B, 13B, 70B and
Mistral~7B, the smallest feasible uniform width ranges from 19 to 24 bits.
Allowing a separate width for every component still leaves the
shortest codeword at 152 bits. We thus give every component
24 bits and use identical wiring for all projections. Our offline
verification enumerates all $256^2$ pairs per projection.
All 675,282,944 reconstructed scalar results agree bit for bit
with the unscaled binary16 reference.

The eight fields occupy 192 consecutive bits. Each side reads
three words in parallel, leaving its fourth macro idle during
compute and available to ordinary host accesses outside compute.
Components 2 and 5 cross word boundaries after 16 and 8 bits,
respectively. Both cuts coincide with byte boundaries, so the
same fixed connections join the fragments on every access.

\subsection{One array access per addition}

Following the bit-parallel digital compute-in-memory (DCIM)
approach of Lee et al.~\cite{lee}, we separate bitwise sensing
from column carry logic. For the selected operand bits $u_i,v_i$,
joint sensing produces $G_i=u_i\land v_i$ and
$Z_i=\neg(u_i\lor v_i)$. Two ones generate a carry, two zeros
kill it, and unequal bits propagate it. With
$P_i=\neg(G_i\lor Z_i)$, the column logic implements
\begin{equation}
 c_{i+1}=G_i\lor(P_i\land c_i),\qquad s_i=P_i\oplus c_i .
 \label{eq:carry}
\end{equation}
Each component starts with $c_0=0$ and repeats its sign-bit
decisions at position 24. For each byte starting at $h=0,8,16$, the lane computes
the carry out $G^*_h$ assuming zero carry in, and $P^*_h$ as
the AND of its eight propagate bits. Its actual carry out is
$c_{h+8}=G^*_h\lor(P^*_h\land c_h)$. Carries stop at component
boundaries.
All 24 bit pairs of all eight components are sensed together.
The first stage combines the byte carries before registering the sums.

In our example, bit 63 is component 2's bit 15.
Both selected bits are one, forcing $c_{16}=1$ across the
macro boundary. The installed integers sum to
$-17{,}312-89{,}344=-106{,}656$. At this magnitude adjacent
binary16 numbers are 64 integer units apart. Since
$106{,}656=1{,}666\cdot64+32$, rounding to nearest with ties
to even picks 1,666 and yields \texttt{0x9E82}.

\subsection{Three stages with a one-cycle initiation interval}

Only the first stage occupies the arrays. For indices accepted
at edge $e$, the lane registers the signed sums at $e+1$, their
signs and magnitudes at $e+2$, and normalized, rounded binary16
values at $e+3$. Scale tags and validity follow the same enables.
The next pair can enter at $e+1$ while the previous sum is still
in flight. A missing input inserts a bubble. Backpressure or a
missing group grant holds the occupied stages and suppresses
compute reads (Figure~\ref{fig:pipe}).

The eight lanes sense $8\times8\times24$ bit pairs in
parallel. With continuous grants and a ready consumer, the
pipeline delivers 64 weights per cycle after fill. Each
pair generates two local decisions, $G_i$ and $Z_i$.
When the selected bits change from $01$ to $10$, both
operand bits toggle but the carry decisions stay at $00$.
Section~\wideRef{sec:frontend}{7.1} measures this effect at
the input to the column logic. Only the
rounded weights and their scale tags travel to the array.

%% file: figures/pipe.tex
\begin{figure*}[t]
\centering
\input{figures/art/pipeline}
\caption{Registered state in two RTL traces. In (a), a new packet leaves every cycle after the first three edges.
In (b), a missing input leaves an empty slot. A hold freezes every stage. P0 remains visible at edge 5 without a second delivery.}
\Description{Valid packets P0 through P3 reach the output on edges 3 through 6 in the first trace and on edges 4, 7, 8 and 9 in the second.}
\label{fig:pipe}
\end{figure*}
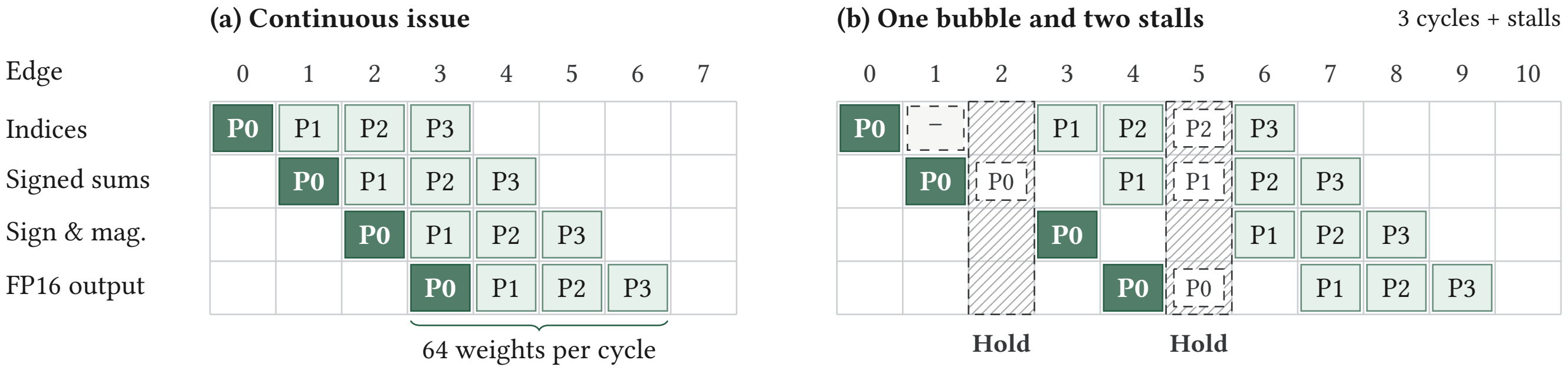

%% file: figures/art/pipeline.tex
\begin{tikzpicture}[dc]
\def\freezeD#1{%
 \fill[hatchD] (#1*21,31) rectangle ++(21,68);
 \draw[Slate,densely dashed] (#1*21,31) rectangle ++(21,68);
 \node[Slate,font=\dnote\bfseries] at (#1*21+10.5,108) {Hold};}
\def\cellD#1#2#3#4{%
 \begin{scope}[shift={(#1*21+10.5,#2*17+39.5)}]
  \ifnum#4=0
   \draw[fill=white,draw=Slate,densely dashed] (-8,-6) rectangle (8,6);
   \node[Slate,noteD] at (0,0) {P#3};
  \else
   \ifnum#3=0
    \filldraw[fill=Pin!81,draw=Pin] (-9.4,-7.4) rectangle (9.4,7.4);
    \node[white,font=\dfont\bfseries] at (0,0) {P#3};
   \else
    \filldraw[fill=Mint!85,draw=Pin!70] (-9.4,-7.4) rectangle (9.4,7.4);
    \node at (0,0) {P#3};
   \fi
  \fi
 \end{scope}}
\foreach \y/\w in {22/Edge,39.5/Indices,56.5/Signed sums,73.5/Sign \& mag.,90.5/FP16 output}{
 \node[anchor=west] at (0,\y) {\w};
}
\foreach \start/\last/\m in {65/7/0,265/10/1}{
 \begin{scope}[shift={(\start,0)}]
  \ifnum\m=0
   \node[titleD] at (0,5) {(a) Continuous issue};
  \else
   \node[titleD] at (0,5) {(b) One bubble and two stalls};
  \fi
  \foreach \k in {0,...,\last}{
   \node[Slate] at (\k*21+10.5,22) {\k};
   \draw[Light] (\k*21,31)--++(0,68);
  }
  \draw[Light] (\last*21+21,31)--++(0,68);
  \foreach \k in {0,...,4}
   \draw[Light] (0,31+17*\k)--++(\last*21+21,0);
  \input{data/timeline\m}
 \end{scope}
}
\draw[decorate,decoration={brace,amplitude=3pt},Pin] (211,101)--(129,101);
\node[Ink,font=\dfont] at (170,111) {64 weights per cycle};
\draw[Slate,dashed,fill=Fog] (287.5,32.5) rectangle (305.5,46.5);
\node[Slate] at (296.5,39.5) {--};
\node[anchor=east,Ink,font=\dnote] at (496,5) {3 cycles + stalls};
\path (248,0)--(248,115);
\end{tikzpicture}

%% file: sections/delivery.tex
\section{Distributed Delivery to a Matrix Accelerator}
\label{sec:delivery}

WIDE splits the $32\times32$ array into two $16\times32$
consumers. At B16 each consumer uses 32 weights per cycle for
the same 16 requests and reduction coordinates. Rows 2674
and 2679 enter the two halves together. At writeback the
array returns row 2674 alongside row 2675.

\input{figures/groups}

\subsection{Placing codebooks at the point of use}

We call each K32 input to the array a \emph{consumer column}.
Four bank groups supply a
column, with each group contributing one eight-weight segment.
Every group contains two independently addressed slots, one per
column. A slot holds a complete copy of both codebooks and the
lane that operates on them. Replication allows two slots to
select the same logical entry without contending for a read port.

\paragraph{Capacity and installation.}
The two original binary16 tables occupy 8\,KiB. Equation~\eqref{eq:install}
expands each pair to 12\,KiB. The four-macro organization
on each side reserves 16\,KiB per pair. Across eight slots the
payload is 96\,KiB and the reservation is 128\,KiB. All 64 macros
remain allocated, of which 48 read on a full issue.
The host waits for the pipeline to empty, then writes 256 bits
in each of four groups per cycle. At 1,024 bits/cycle the four
combinations of slot and table take $4\cdot256=1{,}024$ cycles
to install. A projection reuses this image across output tiles
and batch passes. The next projection pays for a fresh image.

\paragraph{Fixed destinations.}
For bank group $g\in\{0,1,2,3\}$ and consumer $s\in\{0,1\}$,
lane $\ell=g+4s$ receives the index pair for output row $n_s$
and reduction offset $k_0+8g$ in a slice starting at $k_0$.
Component $j\in\{0,\ldots,7\}$ always occupies packet field
\begin{equation}
 i = 8\ell+j=32s+8g+j .
 \label{eq:lane}
\end{equation}
Neither index appears in the routing equation. The compiler
can thus permute the 256 entries of each table independently in
each lane, placing logical entry $a$ at $\pi_{\ell,t}(a)$ for
table $t$ and emitting that physical address directly in the
stream. The lookup requires no runtime address translation.

Figure~\ref{fig:groups} continues the example in
Section~\ref{sec:reconstruction}. Lanes 2 and 4 request logical
entry 231 of table A at the same time. The physical addresses
are 137 and 192. Lane 2's component 2 occupies field 18,
which feeds row 2674 at $k=6720+18=6738$. Lane 4 starts
the second K32 for row 2679. In one issue the front end accepts
128 index bits and two 16-bit scales. It delivers 1,024 bits of
unscaled weights and forwards both scales. The accelerator
applies each scale to its own K32 before the MACs.

\subsection{Choosing row pairs offline}

The compiler pairs output rows to reduce bit transitions
between consecutive index packets. It preserves these pairs
throughout the reduction so that each arriving partial sum
finds its predecessor at the same address. Pairing
nonconsecutive rows trades fewer transitions at the input
for extra reads at writeback.

For each group of eight output rows, consumer 0 takes a
permutation of the four even rows and consumer 1 a permutation
of the four odd rows. Each of the four packet positions $p$
writes one 512-bit word to partial-sum bank $p\bmod2$.
The lower and upper halves hold 16 binary16 results each.
The two single-port banks have 256 words apiece and together
hold a tile of 1,024 output rows.

Let $x_r$ and $y_r$ be the positions of logical rows $2r$ and
$2r+1$ within the group. Restoring that pair in a single round
is possible exactly when
\begin{equation}
 x_r=y_r\quad\text{or}\quad x_r\bmod2\ne y_r\bmod2 .
 \label{eq:restore}
\end{equation}
Equal positions share one word. Opposite parities permit
one read from each bank. Two different positions of equal
parity would demand two addresses from the same single port.
Enforcing the rule on all four pairs leaves 216 of the
$4!\times4!=576$ permutations.

For a fixed address map, the compiler scores a legal pairing by
$A_\Delta+8R$, where $A_\Delta$ counts address-bit transitions over all
K32 slices, including the transition from the previous group,
and $R$ counts pairs that require a second word read.
This heuristic assigns each extra read the cost of eight
bit transitions. The compiler also evaluates address swaps
within each lane and rescores the row order. It emits the
index stream, scales and four read selectors per group in
the resulting order.

\input{figures/restore}

\subsection{Consuming two K32 segments and retiring one pair}

Each slice begins with 16 cycles of activation loading.
The two consumers share these activations across all output
rows in the tile. A weight enters at row 0 or 16 of the original
array. Staggering K32 offset $u$ by $u$ cycles aligns
the downward weight stream with the partial dot products moving
across each row. The two consumers return their results together.
The reference pipeline uses separate binary16 multiplies and
adds with rounding after each operation.

The first slice overwrites each partial-sum word. Later slices
read, add and write back. The write follows the read by three
successful advances. Alternating banks therefore puts the write
and the next read in different banks.
A stall holds the write queue to preserve that parity. After
the last slice, three advances empty the queue.

Only completed results return to logical order.
A four-bit selector $x_r+4y_r$ per logical pair costs $2N$
bits for $N$ output rows. One 128-bit instruction controls
32 pairs. In Figure~\ref{fig:restore}, row 2674 stays with
row 2679 for all $11{,}008/32=344$ slices. Selector 12 then
combines the lower half of P0 and upper half of P3 to return
rows 2674 and 2675 together. These four output pairs cost
six word reads in four rounds. Deferring reordering removes
a per-issue permutation of the weights while retaining the
final half-word selectors, extra reads and drain time.

This mapping fixes where both rows go. Whether to issue
them together depends on how many requests can share them.

%% file: figures/groups.tex
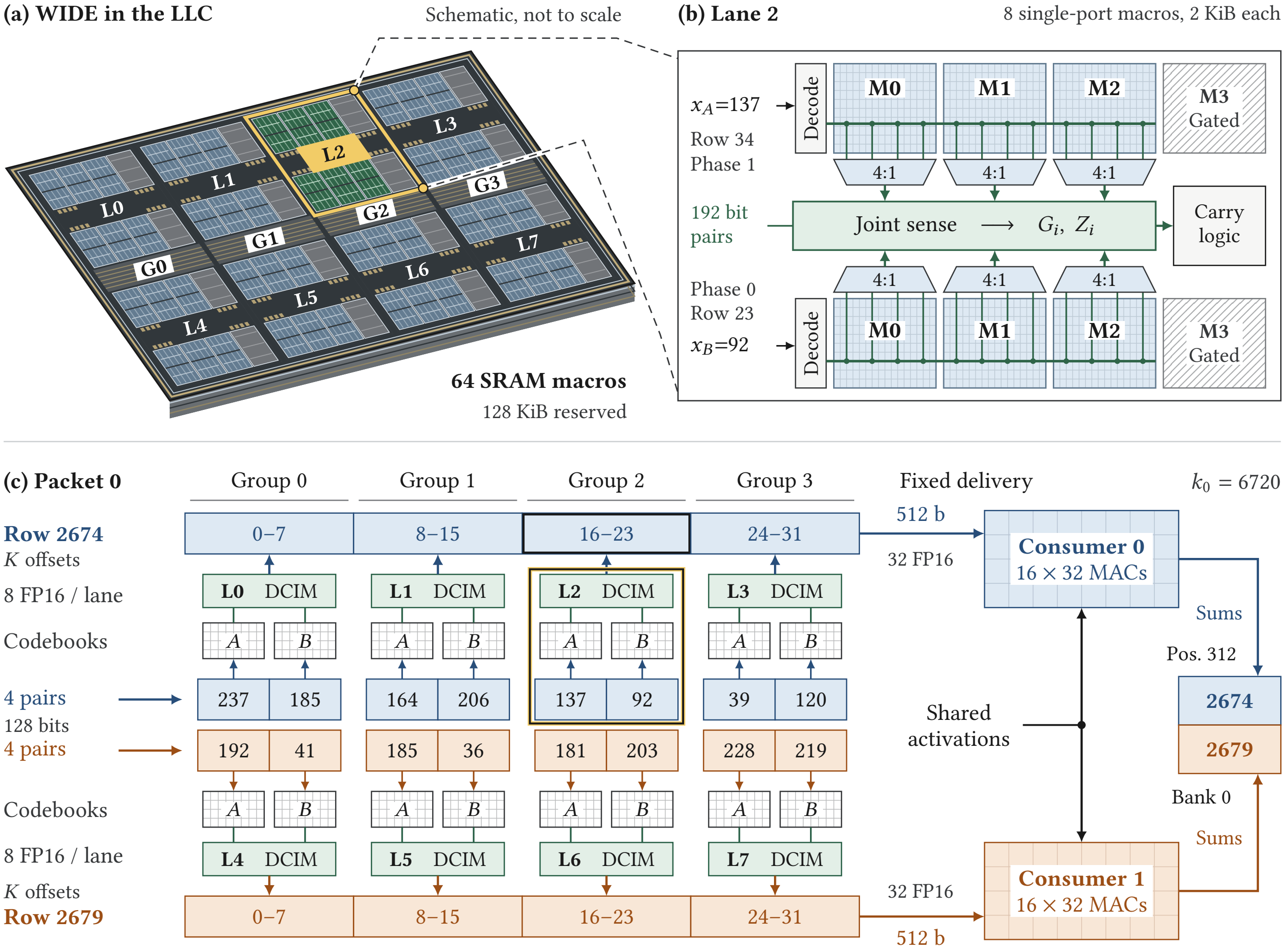
\begin{figure*}[t]
\centering
\input{figures/art/organization}
\caption{From the LLC to the array. (a) The shaded region represents the SRAM reserved for a projection.
(b) Lane 2 has two independent addresses and three active words per side.
(c) Read from the center outwards. Four groups each supply eight weights to each consumer.
Lane 2 supplies offsets 16--23 of row 2674. Both consumers reuse the same activations. The two scales travel separately.}
\Description{Each of four bank groups contains two slots. The first four lanes deliver 32 weights to the upper half of the array.
The other four deliver a different row to the lower half. Both halves write one word together.}
\label{fig:groups}
\end{figure*}

%% file: figures/art/organization.tex
\begin{tikzpicture}[dc]
\input{figures/art/silicon}
\draw[Light] (0,172)--(500,172);
\begin{scope}[shift={(0,183)}]
\path (0,0) rectangle (500,190);
\node[titleD] at (0,5) {(c) Packet 0};
\node[anchor=west,font=\dfont] at (351,5) {Fixed delivery};
\node[anchor=east,Slate] at (500,5) {$k_0=6720$};
\foreach \g in {0,...,3}{
 \pgfmathsetmacro{\X}{104+66*\g}
 \node[font=\dfont] at (\X,5) {Group \g};
 \draw[Rule,line width=.5pt] (\X-31,12) -- (\X+31,12);

}
\foreach \id/\sgn/\col/\tint/\row in {0/-1/Czero/Zone/2674,1/1/Cone/Ztwo/2679}{
 \begin{scope}[shift={(0,100)},yscale=\sgn]
  \node[anchor=west,\col,font=\dhead] at (0,75) {Row \row};
  \node[anchor=west,faintD] at (0,65) {$K$ offsets};
  \node[anchor=west,Slate] at (0,51) {8 FP16 / lane};
  \node[anchor=west,Slate] at (0,33) {Codebooks};
  \node[anchor=west,\col] at (0,10) {4 pairs};
  \draw[trunk,\col] (45,10)--(70,10);
  \foreach \g/\start/\stop in {0/0/7,1/8/15,2/16/23,3/24/31}{
   \pgfmathsetmacro{\X}{104+66*\g}
   \pgfmathtruncatemacro{\Lid}{\g+4*\id}
   \begin{scope}[shift={(\X,0)}]
    \foreach \k/\side/\txt in {-14/A/A,14/B/B}{
     \filldraw[fill=\tint,draw=\col] (\k-14,2) rectangle (\k+14,18);
     \node[Ink,font=\dfont] at (\k,10) {\csname dc\side\romannumeral\numexpr\Lid+1\relax\endcsname};
     \draw[wire,\col] (\k,18)--(\k,26);
     \begin{scope}[shift={(\k-12,26)}]
      \dgrid{Slate}{white}{24}{14}
      \node[fill=white,inner xsep=2pt,noteD] at (12,7) {$\txt$};
     \end{scope}
     \draw[Pin,line width=.65pt] (\k,40)--(\k,46);
    }
    \filldraw[draw=Pin,fill=Mint] (-26,46) rectangle (26,59);
    \node[Ink,font=\dnote] at (0,52.5) {\textbf{L\Lid}\quad DCIM};
    \draw[trunk,\col] (0,59)--(0,67);
    \filldraw[draw=\col,fill=\tint] (-33,67) rectangle (33,83);
    \node[\col] at (0,75) {\start--\stop};
    \ifnum\Lid=2
     \draw[SiFocus,line width=1.7pt] (-30,0.6) rectangle (30,61);
     \draw[Ink,line width=.75pt] (-30,0.6) rectangle (30,61);
     \draw[Ink,line width=.85pt] (-32.5,67.5) rectangle (32.5,82.5);
    \fi
   \end{scope}
  }
  \draw[trunk,\col] (335,75)--(384,75);
  \node[\col,font=\dfont] at (359,83) {512 b};
  \node[Slate,noteD] at (359,65) {32 FP16};
  \begin{scope}[shift={(384,46)}]
   \dgrid{\col}{\tint}{76}{38}
   \node[fill=white,inner sep=2pt,align=center,text=\col] at (38,19)
       {\textbf{Consumer \id}\\$16\times32$ MACs};
  \end{scope}
  \draw[trunk] (422,0)--(422,46);
  \draw[trunk,\col] (460,65)--(491,65)--(491,19);
  \node[anchor=east,\col,noteD] at (485,44) {Sums};
  \filldraw[fill=\tint,draw=\col] (460,0) rectangle (500,19);
  \node[\col,font=\dfont\bfseries] at (480,9.5) {\row};
 \end{scope}
}
\node[anchor=west,font=\dnote,Slate] at (0,100) {128 bits};
\draw[Ink,line width=.72pt] (399,100)--(422,100);
\fill (422,100) circle (1.6pt);
\node[align=center,fill=white,inner sep=2pt] at (374,100) {Shared\\activations};
\node[noteD,align=center] at (469,72) {Pos. 312};
\node[noteD,align=center] at (469,128) {Bank 0};
\end{scope}
\end{tikzpicture}

%% file: figures/restore.tex
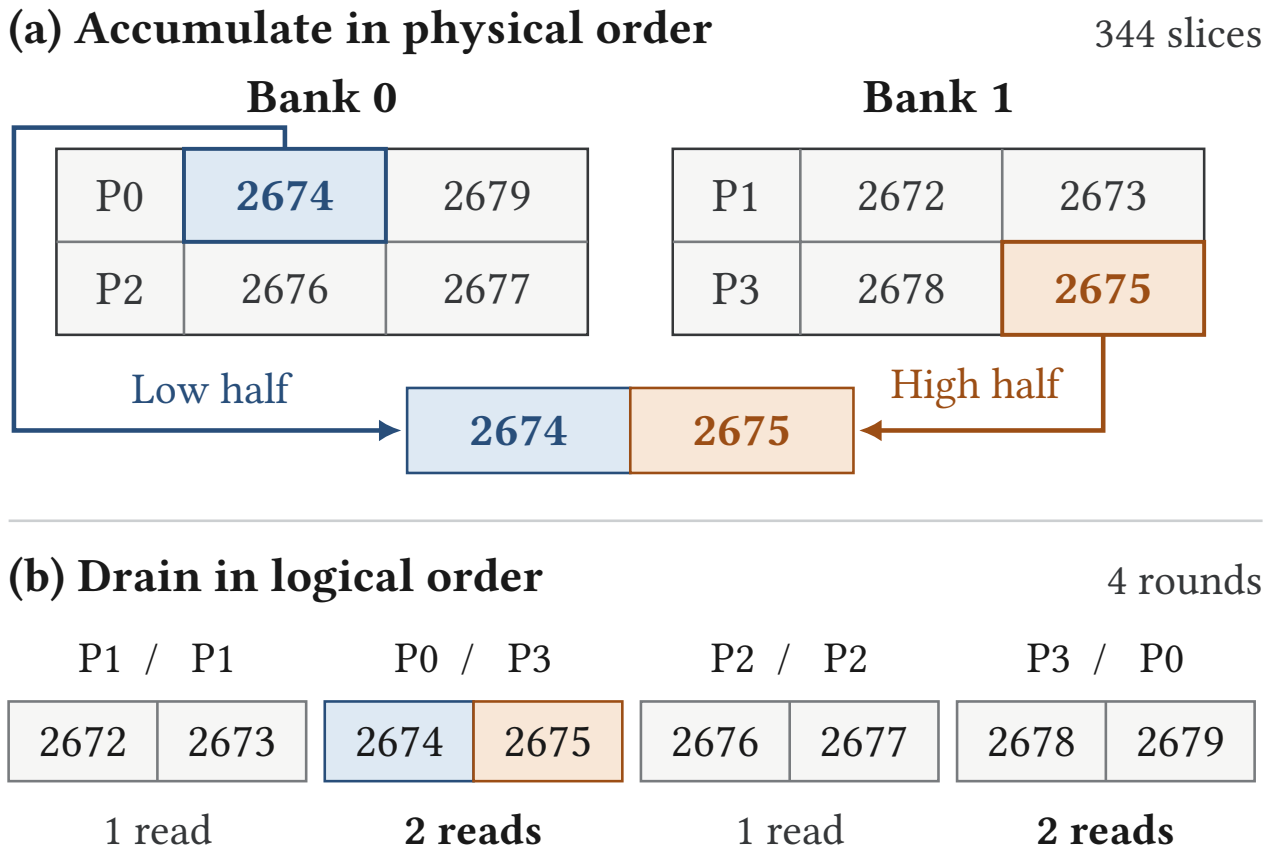
\begin{figure}[t]
\centering
\input{figures/art/drain}
\caption{Restoring consecutive rows after 344 K32 slices.
P0 and P3 occupy opposite banks, so retrieving rows 2674 and 2675 takes two reads in one round.}
\Description{Four physical packet positions supply four consecutive row pairs using six single-port reads in four rounds.}
\label{fig:restore}
\end{figure}

%% file: figures/art/drain.tex
\begin{tikzpicture}[dc]
\node[titleD] at (1,5) {(a) Accumulate in physical order};
\node[anchor=east,faintD] at (237,5) {344 slices};
\foreach \x/\b in {10/0,126/1}{
 \begin{scope}[shift={(\x,0)}]
  \node[font=\dfont\bfseries] at (50,17) {Bank \b};
  \draw[Slate] (0,27) rectangle (100,62);
  \fill[Fog] (.4,27.4) rectangle (99.6,61.6);
  \draw[Rule] (0,44.5)--(100,44.5) (24,27)--(24,62) (62,27)--(62,62);
 \end{scope}
}
\foreach \x/\y/\p/\a/\b in {10/35.75/0/2674/2679,126/35.75/1/2672/2673,10/53.25/2/2676/2677,126/53.25/3/2678/2675}{
 \node[Slate] at (\x+12,\y) {P\p};
 \node[Slate] at (\x+43,\y) {\a};
 \node[Slate] at (\x+81,\y) {\b};
}
\filldraw[fill=Zone,draw=Czero,line width=.74pt] (34,27) rectangle (72,44.5);
\filldraw[fill=Ztwo,draw=Cone,line width=.74pt] (188,44.5) rectangle (226,62);
\node[Czero] at (53,35.75) {\textbf{2674}};
\node[Cone] at (207,53.25) {\textbf{2675}};
\draw[trunk,Czero] (53,27)--(53,23)--(2,23)--(2,80)--(75,80);
\draw[trunk,Cone] (207,62)--(207,80)--(161,80);
\filldraw[fill=Zone,draw=Czero] (76,72) rectangle (118,88);
\filldraw[fill=Ztwo,draw=Cone] (118,72) rectangle (160,88);
\node[Czero] at (97,80) {\textbf{2674}};
\node[Cone] at (139,80) {\textbf{2675}};
\node[noteD,Czero] at (39,72) {Low half};
\node[noteD,Cone] at (183,72) {High half};
\draw[Light] (1,97)--(237,97);
\node[titleD] at (1,108) {(b) Drain in logical order};
\node[anchor=east,faintD] at (237,108) {4 rounds};
\foreach \i/\a/\b/\x/\y in {0/2672/2673/1/1,1/2674/2675/0/3,2/2676/2677/2/2,3/2678/2679/3/0}{
 \begin{scope}[shift={(59.5*\i,0)}]
  \node[noteD] at (29,123) {P\x\enspace / \enspace P\y};
  \ifnum\i=1
   \filldraw[fill=Zone,draw=Czero] (1,131) rectangle (29,146);
   \filldraw[fill=Ztwo,draw=Cone] (29,131) rectangle (57,146);
  \else
   \draw[fill=Fog,draw=Rule] (1,131) rectangle (57,146);
   \draw[Rule] (29,131)--(29,146);
  \fi
  \node at (15,138.5) {\a};
  \node at (43,138.5) {\b};
  \ifnum\x=\y
   \node[faintD] at (29,155) {1 read};
  \else
   \node[font=\dnote\bfseries] at (29,155) {2 reads};
  \fi
 \end{scope}
}
\end{tikzpicture}

%% file: sections/provisioning.tex
\input{data/tiles}
\input{data/grants}
\section{The Parallelism--Reuse Model}
\label{sec:provisioning}

WIDE's bit-parallel DCIM lanes can feed one or two K32
columns ($C=1,2$). When do 64 weights per cycle beat 32?
With a fixed MAC budget, parallelism across output rows
competes with weight reuse across requests.

At B16 with 512 effective MACs, four lanes serve all 16
requests ($32\times16=512$) in one \emph{pass} over the
indices and scales. Eight lanes serve eight ($64\times8=512$)
and repeat the stream for the other eight. Codebooks stay
resident. For each K32 slice of a 1,024-row tile, both
widths spend 1,024 cycles issuing weights. Eight lanes
use two passes of 512 cycles each, filling and draining
the pipeline twice. They take 6.5\% more projection cycles
on Llama~2 7B at 320 bits/cycle, yet win at 384 and
1,024 MACs (Figure~\ref{fig:resources}a, 183\,KiB).

MACs set the pass count. SRAM affects the cost per pass.
The second column reserves another 64\,KiB for codebooks,
which can force smaller tiles and more pipeline restarts.
We compare both widths with inputs ready, then add transfers
and bank contention. We sum all seven projections across
layers. Common attention time cancels against Vortex
Auto~\cite{vortex} at 500\,MHz with a 1,024-token prompt.

\input{figures/resources}

\subsection{How many requests share each weight?}

\paragraph{Which widths fit?}
Let $S_g$ be the KiB available for codebooks in group $g$.
Each column consumes one independently addressable 16\,KiB
slot in \emph{every} group. A necessary condition is
\begin{equation}
 C\le \min\!\left(2,\min_g\left\lfloor S_g/16\right\rfloor\right).
 \label{eq:slots}
\end{equation}
Evenly split, 128\,KiB supplies two columns. A split of
$(16,32,32,48)$ leaves group 0 short because group 3 cannot
drive its eight fixed fields. Full rate requires $32C$ scale
operations and, on average, $256C$ bits of partial-sum writes
per cycle. The array accepts at most 64 weights per cycle.

\paragraph{Pass count.}
Each request uses $32C$ of $M$ effective MACs. With a
16-request limit, the maximum occupancy $h_C$ and minimum
pass count $p_C$ for batch size $B$ are
\begin{equation}
 h_C=\min\!\left(16,\left\lfloor\frac{M}{32C}\right\rfloor\right),
 \qquad p_C=\ceildiv{B}{h_C}.
 \label{eq:passes}
\end{equation}
A mapping is feasible for $h_C\ge 1$. We vary $M$ by
limiting active requests on the 1,024-MAC array, keeping
the pipeline and its 16-cycle load fixed.

\paragraph{Sizing the array.}
At least one of $p$ passes must serve $\lceil B/p\rceil$
or more requests. A cap of that size suffices. For
$\lceil B/16\rceil\le p\le B$, the minimum MAC budget is
\begin{equation}
 M_{\min}(C,p)=32C\ceildiv{B}{p}.
 \label{eq:inverse}
\end{equation}
For B16, a single pass on two columns takes 1,024 MACs.
B17 already requires two passes, even on the full array.
Serving nine requests on the first pass and eight on the
second requires only 576 effective MACs. A design sized for B17 alone would
therefore miss the single-pass opportunity at B16.

\subsection{When does widening save cycles?}

A projection has $N$ output rows, $S=K/32$ slices and
$J=\lceil N/T\rceil$ tiles of at most $T$ rows. All tested
tile heights, including tails, are multiples of 64. With inputs
ready, one pass occupies the array and its feeding pipeline for
\begin{equation}
 H_C(T)=S\left(N/C+68J\right)+16J\ind{C=1}
 \label{eq:service}
\end{equation}
cycles. The two-column path pays 16 cycles to load activations,
51 for delivery through the front end and array, and one
acceptance cycle per slice and tile. The one-column model uses
a longer 67-cycle return path and one acceptance cycle. It
overlaps subsequent loads with the previous slice, leaving a
16-cycle startup per tile.

Let $\mathcal H_C$ sum $H_C$ across projections at the
tile size available to width $C$. Every pass pays this
cost, even the last, partially occupied pass. Comparing
$p_2\mathcal H_2$ with $p_1\mathcal H_1$ gives the
\emph{parallelism--reuse criterion}. Eight lanes reduce
array service time exactly when
\begin{equation}
 \boxed{\underbrace{\frac{p_2}{p_1}}_{\text{pass count ratio}}
   \quad < \quad
   \underbrace{\frac{\mathcal H_1}{\mathcal H_2}}_{\text{speedup per pass}}}.
 \label{eq:payoff}
\end{equation}
In Figure~\ref{fig:resources}a, eight lanes save service cycles
when the pass ratio beside a row is smaller than the speedup
above a column.

\paragraph{Read down the 183\,KiB column.}
Both widths fit 1,024-row tiles. On Llama~2 7B, one pass
takes 6,749,216 service cycles per layer with four lanes
and 3,586,432 with eight, a fixed $1.882\times$ speedup.
At 384 MACs the pass ratio is $3/2<1.882$, so eight lanes
save 20.0\% of projection cycles. At 512 MACs, four lanes
reach one pass first. The ratio rises to $2/1$, so eight
lanes cost $2/1.882-1\approx6.3\%$ more service cycles
and 6.5\% more cycles including transfers. At 1,024 MACs
both finish in one pass and eight lanes save 46.4\%.
Both widths get faster, but their pass counts fall at
different MAC budgets.

\subsection{How much SRAM makes widening worthwhile?}

\paragraph{Read across the 384-MAC row.}
The pass ratio stays at $3/2$. SRAM determines the speedup
per pass. Codebook replicas shrink buffers, raising the tile
count $J$ and repeating the 68-cycle overhead in
Equation~\eqref{eq:service}. Logical storage in bytes is
\begin{equation}
 R_C(T)=65{,}536C+32T+2(1{,}024+10T)+(C-1)T/4 .
 \label{eq:footprint}
\end{equation}
We consider $T$ in steps of 64 rows up to 1,024. The terms
cover codebooks, 16 partial sums per output row,
two input buffers, and row selectors. Each input buffer holds
one $16\times32$ binary16 activation tile and 80 bits per
output row for indices and scale. With $T=1{,}024$, one column
needs 118\,KiB and two need 182.25\,KiB. The capacity sweep reallocates storage
between buffers at fixed port counts.

\begin{table}[t]
\caption{At 384 MACs, eight lanes need three passes and
four lanes need two. The speedup per pass crosses 1.5.
Llama~2 7B, B16, 320 bits/cycle. Projection cycles in
millions include transfers. Bold marks the faster width.}
\label{tab:tiles}
\centering
\begin{tabular}{@{}rrrrr@{}}
\toprule
KiB & $T_2$ & $\mathcal H_1/\mathcal H_2$ & 4 lanes & 8 lanes\\
\midrule
\widetiles
\bottomrule
\end{tabular}
\end{table}

Both budgets in Table~\ref{tab:tiles} fit eight slots and
keep $T_1=1{,}024$. Going from 149 to 150\,KiB crosses the
153,184-byte threshold for $T_2=384$. Eight lanes now need
113 tiles per layer instead of 135. Their speedup rises from
1.491 to 1.567, crossing 1.5. With the same ports, eight
lanes go from costing 0.9\% more cycles to saving 4.0\%.

\paragraph{Which resource should grow?}
Consider 768 MACs and 64\,KiB for codebooks alone, with
separate 1,024-row buffers. Adding 256 MACs still leaves
only one column. Adding 64\,KiB alone enables two columns
but still requires two passes. Neither upgrade alone saves
cycles. Together they cut Llama~2 7B projection time from
217.47 to 116.63 million cycles. Across the four models
the joint gain is $1.865$--$1.877\times$.

\subsection{When do transfers change the choice?}

To turn Equation~\eqref{eq:payoff} into a scheduling decision,
we include input stalls, writeback and installation. Let $W$
be the link width in bits/cycle, $n$ the rows in a tile and
$b$ the requests in this pass. After the first $512b$ activation
bits arrive, the remaining $I$ input bits can overlap $H$
service cycles, where
\begin{align}
 I &= 80nS + 512b(S-1) + 2n(C-1), \nonumber\\
 H &= S(n/C+68)+16\ind{C=1}.
 \label{eq:inputs}
\end{align}
By default, every pass streams four 16-bit index pairs and one
16-bit scale per row per slice. Activations are shared within a tile. Row
selectors travel once per tile per pass. The estimate for this
tile, including the final drain, is
\begin{align}
 L &= \ceildiv{512b}{W}+\max\!\left(H,\ceildiv{I}{W}\right)
        +L_{\mathrm{out}},\nonumber\\
 L_{\mathrm{out}} &=4+\frac{(C-1)n}{64}
             +\max\!\left(\frac n2,\ceildiv{16bn}{W}\right).
 \label{eq:latency}
\end{align}
The drain reads one pair per round, fetches an instruction per
64 rows in the dual-column case, and transmits $16bn$ bits.
The model reserves four tail cycles, one more than the three
writeback advances. We sum $L$ over
tiles and passes and charge each projection
$\lceil 524{,}288C/\min(W,1{,}024)\rceil$ installation cycles
plus one release cycle.

\paragraph{Choosing a width and beating Vortex.}
At B16 with streamed scales and 1,024 MACs, Llama~2 7B first
benefits from the second column at 84 bits/cycle. It first beats the original
Vortex automatic schedule at 86 bits/cycle
(Figure~\ref{fig:resources}b). Across the four models this
second threshold spans 84--86 bits/cycle. Two K32 segments
require $2\cdot80=160$ bits per issue. At 160 bits/cycle the
tested schedules eliminate input stalls, although the output
can still block. Winning at 86 bits/cycle is possible because
the competing schedule also pays for transfers and the array
can benefit from a partially utilized second column.

\paragraph{Resolving close decisions.}
Equation~\eqref{eq:latency} averages arrivals over a tile.
Our cycle scheduler tracks two finite input buffers, single-port
updates and a two-pair output queue. We use its one-pass costs
to check near ties.

We can often rule out a width without enumerating every tile
height and request count per pass. For a fixed $C$, take the largest affordable
tile and $p=p_C$. Sum over the seven projections in one layer.
Let $J_\Sigma$ and $N_\Sigma$ count tiles and output rows,
$X=\sum [80NS+2N(C-1)]$ count index, scale and selector bits per
pass, and $Y=\sum 16KJ$ count activation bits per request.
With $\mathcal H_C$ summed over the same layer, a lower bound
in cycles before installation and release is
\begin{align}
 L_{\rm in} &= \max\!\left(p(\mathcal H_C+J_\Sigma),
                       \ceildiv{pX+BY}{W}\right),\nonumber\\
 L_{\rm lb} &= L_{\rm in} +
 \max\!\left(pN_\Sigma\left(\frac12+\frac{C-1}{64}\right),
                    \ceildiv{16BN_\Sigma}{W}\right).
 \label{eq:lower}
\end{align}
Each tile needs at least one startup cycle. Pooling transfers
across tiles relaxes arrival constraints. Shrinking a tile or
adding a pass cannot decrease either term. The drain follows
the final slice of each tile, so its bound adds to the first.
We restore installation and release costs on both sides.

A feasible schedule with the largest tile and a cap of
$\lceil B/p\rceil$ requests gives an upper bound from the
replayed pass costs. If one width's upper bound is below the
other's lower bound, we discard the latter. Ties favor four
lanes. Otherwise we compare feasible tile sizes and request
counts.

Section~\wideRef{sec:prediction}{7.3} checks these choices
against exhaustive search and tests the cycle predictions.

\subsection{How much bank contention can WIDE tolerate?}

For a chosen width we now ask when WIDE keeps its lead
over an uncontended Vortex. A group grant covers both local slots. The eight-lane path
therefore needs four simultaneous grants, just like the
four-lane path. For a single pass over $n$ rows, two
columns need $n/2+3$ successful advances per slice.
If two passes replace one, the total rises to $n+6$,
compared with $n+3$ for one column. Summing over layers,
projections, passes and tiles gives
\begin{equation}
 F_C=\sum S(n/C+3),
 \label{eq:grants}
\end{equation}
where three advances empty the front end at the end of each
slice. Let $q$ be the probability of a joint grant on an
eligible cycle, independently sampled across cycles. The
expected number of denied cycles is
$\bar Z=F_C(1/q-1)$, since each success takes $1/q$ trials on
average. With independent group denials of
probability $d$, $q=(1-d)^4$. With perfectly synchronized
denials, $q=1-d$.

Let $T_0$ be the conflict-free projection time in cycles, $V$ the
uncontended baseline time in WIDE cycles, and $D$ the input
wait cycles in the conflict-free schedule. If transfers can
continue during a denial, up to $D$ cycles of waiting can
overlap. Thus the expected projection time satisfies
\begin{equation}
 T_0+\max(0,\bar Z-D)\ \le\ \mathbb{E}[T_{\rm proj}]
 \ \le\ T_0+\bar Z .
 \label{eq:overlap}
\end{equation}
For $D=0$ and $V>T_0$, WIDE is faster in expectation exactly when
\begin{equation}
 q>\frac{F_C}{F_C+V-T_0}.
 \label{eq:grantthreshold}
\end{equation}
If $V\le T_0$, perfect grants already fall short of a strict win.
When $D>0$, Equation~\eqref{eq:grantthreshold} remains sufficient.
Replacing the denominator by $F_C+V-T_0+D$ gives the necessary
threshold. We replay the interval between them and use explicit
traces for bursty denials.

\begin{table}[t]
\caption{Joint grant rate at break-even for eight lanes on
Llama~2 7B at 1,024 bits/cycle. Projection cycles ($T_0,V$) and
front-end advances ($F_2$) are in millions. A dash means that
even uninterrupted grants cannot beat Vortex.}
\label{tab:grants}
\centering
\begin{tabular}{@{}rlrrrr@{}}
\toprule
$B$ & Vortex mode & $T_0$ & $V$ & $F_2$ & $q_{\rm crit}$\\
\midrule
\widegrants
\bottomrule
\end{tabular}
\end{table}

\paragraph{Overlap with input stalls.}
Consider B16 on Llama~2 7B at 96 bits/cycle with independent
10\% denials per group. A model that adds all denials to
conflict-free time predicts a slowdown to $0.878\times$.
Across eight synthetic traces the mean 53,292,904 denied cycles
coincide with a reduction of 53,284,456 input wait cycles.
Only 8,448 additional cycles remain visible. The resulting
speedup is $1.122\times$. This overlap requires DMA to keep
moving data while the front end waits.

\paragraph{Batch dependence.}
Table~\ref{tab:grants} separates two effects that change
the margin $V-T_0$. From B7 through B15, WIDE streams the
weights once. Vortex builds activation-dependent tables
in its multiply-first (MUF) mode, so its time grows with
batch size. At B16 it switches to lookup-first (LUF) and
reuses reconstructed weights. WIDE needs essentially the same
time as at B15, yet its tolerable interference falls. At B17
WIDE needs a second pass while Vortex stays in LUF. Now even
perfect grants cannot recover the lead.

Across the four models at 1,024 bits/cycle, the break-even
joint grant rate ranges from 88.62\% to 90.20\% at B8 and
from 50.44\% to 50.58\% at B16. For example, independent 10\%
denials in each group give $q=0.9^4=0.6561$. This is sufficient
for all four models at B16 and insufficient for any at B8.

\paragraph{Design implication.}
At B16 with 1,024-row tiles and 320 bits/cycle, use one
slot per group at 512 MACs and two at 1,024. Both choices
finish in one pass. For other budgets, compare the pass
ratio with the speedup per pass, include transfers, then
check the grant margin against Vortex.

%% file: data/tiles.tex
\newcommand{\widetiles}{%
149 & 320 & 1.491 & \textbf{433.72} & 437.69\\
150 & 384 & 1.567 & 433.72 & \textbf{416.46}\\%
}

%% file: data/grants.tex
\newcommand{\widegrants}{%
7 & MUF & 115.71 & 111.91 & 101.79 & --\\
8 & MUF & 115.71 & 127.89 & 101.79 & 89.31\%\\
15 & MUF & 115.71 & 239.71 & 101.79 & 45.08\%\\
16 & LUF & 115.71 & 215.17 & 101.79 & 50.58\%\\
17 & LUF & 231.18 & 217.45 & 203.57 & --\\%
}

%% file: figures/resources.tex
\begin{figure*}[t]
\centering
\includegraphics[width=.97\textwidth]{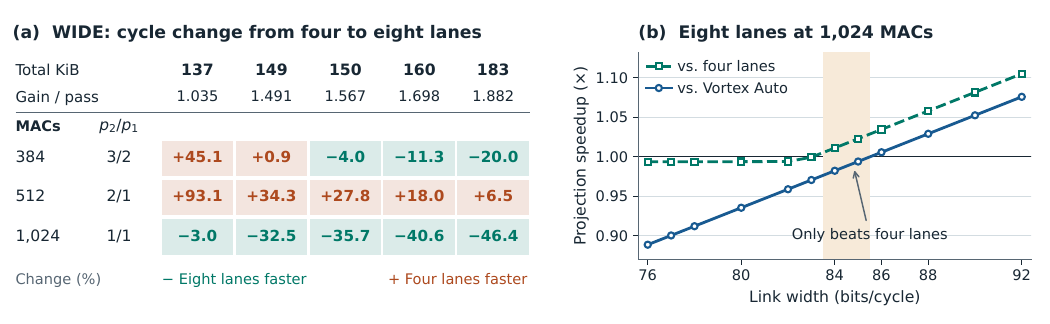}
\caption{Llama~2 7B, B16, continuous grants. (a) Read down a column to vary the pass ratio at fixed total SRAM,
or across a row to vary the speedup per pass at fixed MAC count. Cells show the change in projection cycles including transfers at 320 bits/cycle.
(b) With 1,024-row tiles, eight lanes beat four at 84 bits/cycle and Vortex Auto at 86.}
\Description{Down the 183 KiB column, the pass ratio moves from 1.5 to 2 to 1 against a speedup of 1.882.
Eight lanes win at 384 and 1,024 effective MACs, and four win at 512.
Across the 384-MAC row, raising total SRAM from 149 to 150 KiB increases the speedup per pass from 1.491 to 1.567.
It crosses the pass ratio of 1.5 and eight lanes win. The line plot separates the bandwidth thresholds for beating four lanes and Vortex Auto.}
\label{fig:resources}
\end{figure*}

%% file: sections/methodology.tex
\section{Evaluation Methodology}
\label{sec:method}

\subsection{Workloads and comparison points}
We use the published ISTA-DASLab two-codebook, eight-bit-index
AQLM checkpoints~\cite{aqlm} of Llama~2~\cite{llama} and
Mistral 7B Instruct v0.2~\cite{mistral} (Table~\ref{tab:workloads}).
We measure delivery at three boundaries. The decoder emits
unscaled FP16 weights. Projection time $P$ includes weight
delivery, scaling, multiplication, accumulation and writeback
for query, key, value, output, gate, up and down across all
layers. A modeled decode step adds attention time $A$ and
produces one token per sequence. With $B$ requests,
throughput is $B/(P+A)$. Speedups divide Vortex time by
WIDE time at the same boundary. Step savings are
$1-E_W/E_V$. Ranges span the four models.

\begin{table}[t]
\caption{AQLM checkpoints. $L$ counts layers, $d$ is the hidden
width and $f$ the feed-forward width. Q/KV counts attention heads.
The last column identifies the checkpoint revision.}
\label{tab:workloads}
\centering\small
\begin{tabular*}{\columnwidth}{@{\extracolsep{\fill}}lrrrrl@{}}
\toprule
Model & $L$ & $d$ & $f$ & Q/KV & Revision\\
\midrule
Llama 2 7B  &32&4,096&11,008&32/32&\texttt{017ede14}\\
Llama 2 13B &40&5,120&13,824&40/40&\texttt{5a363b70}\\
Llama 2 70B &80&8,192&28,672&64/8&\texttt{5bcef8c5}\\
Mistral 7B  &32&4,096&14,336&32/8&\texttt{314ccab4}\\
\bottomrule
\end{tabular*}
\end{table}

We model both systems at 500\,MHz with 1,024 FP16 MACs
and a 1,024-bit/cycle link (64\,GB/s). The main sweep uses
the reference consumer for cycle, area and energy estimates.
We also replay a deeper FP16 pipeline at B16.
In separate post-synthesis checks, WIDE's digital front end
and four local paths in the deeper FP16 pipeline meet setup
and hold constraints at 2\,ns.

WIDE assigns 32\,KiB in each of
four groups to codebooks, in addition to working buffers. By
default it installs each projection once, streams a 16-bit scale
per K32 segment and receives every requested grant. We sweep
61 batch sizes from B1 to B64, holding out B19, B37 and
B55. Six link widths (64, 96, 128, 160, 256 and 1,024
bits/cycle) give 1,464 model--batch--width points. We apply
the requested link width to both designs and attention.

\paragraph{Full-batch baselines.}
Both systems receive one call per projection at the original
batch size, which determines Vortex's loop order.
We run the released Vortex simulator~\cite{vortex} at revision
\texttt{e217a47c84ed}. Its automatic policy (\emph{Auto}) uses
multiply-first (MUF) through B15, then lookup-first (LUF)
with loop order \texttt{knm} through B32 and \texttt{mkn}
thereafter. We also run fixed LUF and a
\emph{per-projection} policy that chooses the faster of MUF and LUF
independently for each projection.
Switching is free. All policies use the same attention schedule.

\paragraph{Independent KV histories.}
Each sequence attends to its own 1,024 previous tokens and
the current token. Both systems use the simulator's dense
FP16 attention option, with AQLM on the projections only.
We charge $B$ serial executions of the native single-sequence
QK, softmax and SV kernels per layer. Query heads within
one sequence share their KV head where applicable.
For $L$ layers and $H_{\rm KV}$ heads of width 128, reading
the two tensors costs $2LBH_{\rm KV}\cdot128\cdot1{,}025\cdot16$
bits before other traffic. The K and V projections pay
for writing the new entries. Attention reads them once.
We do not overlap attention with projections.

\begin{figure}[t]
\centering
\includegraphics[width=.98\columnwidth]{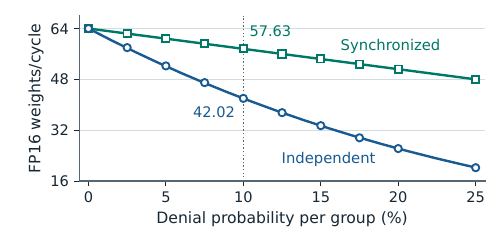}
\caption{Sustained decoder output. Markers pool four RTL
traces of 16,384 packets at each operating point. Lines
show $64q$ for joint grant probability $q$.}
\Description{At ten percent denials per group, synchronized
denials sustain 57.63 weights per cycle and independent
denials sustain 42.02.}
\label{fig:front}
\end{figure}
\input{figures/validation}
\subsection{RTL replay and cost models}
\paragraph{Function and scheduling.}
We check Verilator outputs against binary16 sums before scaling.
For complete tiles, an independent reference applies the row
scale and rounds each multiply and add separately in natural
row order. We use real indices and synthetic activations.
Our RTL models joint sensing in SRAM as the bitwise AND and
NOR of the selected codewords. On each granted access, the
column logic uses these signals to propagate carries and
register the sums in the first pipeline stage.
A separate cycle scheduler tracks arriving inputs, finite
queues, backpressure and output drain. We froze projection predictions before replay. We compare
them with the corresponding projection cycles, excluding
the common attention term from both. Error is absolute
cycle difference divided by replay cycles. We report the
nearest-rank 95th percentile.
Shared-cache tests pair synthetic grant calendars for WIDE
with uncontended Vortex runs. Slots are available for
reinstallation at tile boundaries with zero reclamation
or dirty-writeback cost. We average cycles across eight
seeds before taking ratios.

\paragraph{Area and local energy.}
We map digital logic to Nangate45 with Yosys/ABC~\cite{yosys}.
We estimate power in OpenSTA at the modeled frequency using
5\,fF loads and zero-delay switching traces. We divide area
and digital energy by 2.857 and 1.703,
respectively, for 28\,nm equivalents~\cite{deepscale}. We model single-port
SRAM reads with CACTI~\cite{cacti}. We use an OpenRAM-based
area proxy~\cite{openram} for additional sense circuits and
a NeuroSim-derived model~\cite{neurosim} for their switching
and leakage.

Local energy covers decoder logic and SRAM accesses per
eight unscaled weights. For local costs we implement a
two-stage lookup-first decoder in RTL sized to one K32
input of the Vortex array. It produces 32 weights from
64 reads of 16 bits each cycle. WIDE delivers 64 from
48 reads of 64 bits each. We vary the cost of a 64-bit read
while holding the 16-bit read at 0.274\,pJ. Our primary
estimate uses 1.097\,pJ for a 64-bit read with 4:1 column
multiplexing, matching the RTL ratio. We also evaluate a
2:1 organization at 0.804\,pJ.

\paragraph{Step energy.}
We use Vortex's event costs~\cite{vortex,accelergy}, correcting
the SRAM name matching so that suffixed buffers incur dynamic
access costs. We retain base leakage and replace the affected
lookup and temporary-buffer activity with WIDE installation,
reconstruction, scale, alignment and partial-sum events. Above
B16 we compose dynamic costs from individual passes, removing
duplicate installations. We add the $B$ attention calls'
on-chip activities and DRAM transfers once per layer and
recompute time-dependent costs over the entire step. DRAM
costs 12.23\,pJ per transferred bit plus 2.00616\,W for the
duration of the step.

\paragraph{Common power cap.}
For dynamic energy $D$, time-dependent power $I$ and cap
$P>I$, ideal fixed-voltage throttling gives
\begin{equation}
T_P=\max\{T,D/(P-I)\},\qquad E_P=D+I T_P .
\label{eq:cap}
\end{equation}
We enumerate the $2^7$ full-batch Vortex kernel assignments,
reusing each assignment across layers. At each cap we compare
time to the fastest assignment and energy to the least
energy-intensive one. The two objectives may select different
policies.

%% file: figures/validation.tex
\begin{figure*}[t]
\centering
\includegraphics[width=\textwidth]{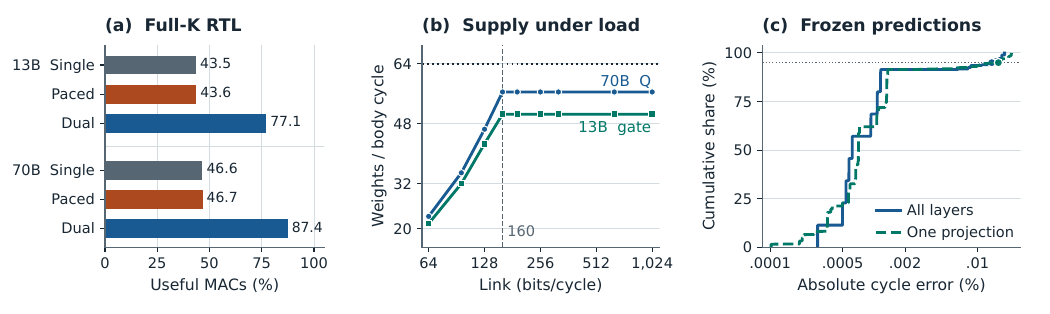}
\caption{(a) Useful MAC utilization for two full-$K$ tiles including installation and writeback. Single accepts 32 weights per cycle.
Paced accepts 64 every other cycle and Dual accepts 64 every cycle. (b) Replay of the same shapes,
including activation loads and pipeline gaps. The dotted line marks peak delivery. (c) Empirical CDFs of absolute
percentage error for single projections and all projections across all layers, relative to cycle replay. Dots mark the 95th percentiles on a log-scale error axis.}
\Description{Paced and Single nearly coincide. Continuous dual delivery raises utilization on both tiles. The two blocks reach 50.57 and 56.50 weights per body cycle.
The 95th-percentile error for all projections combined is 0.013705 percent.}
\label{fig:validation}
\end{figure*}

%% file: sections/evaluation.tex
\section{Evaluation}
\label{sec:evaluation}

\subsection{Decompression throughput, area and energy}
\label{sec:frontend}
\input{data/projection}
\input{data/front}
\begin{table}[t]
\caption{Weight delivery on Llama~2 7B at 64\,GB/s.
The upper panel covers all seven projections across all
layers. The lower panel reports local RTL costs before
scaling. We implement one LUF input for comparison.
Area is incremental to SRAM in 28\,nm-equivalent mm$^2$.}
\label{tab:front}
\centering\small
\setlength{\tabcolsep}{2pt}
\begin{tabular*}{\columnwidth}{@{\extracolsep{\fill}}lrr@{}}
\toprule
\textbf{B16 projections} & Vortex Auto & WIDE\\
\midrule
\wideprojection
\midrule
\textbf{Local RTL} & Single LUF input & WIDE\\
\midrule
\widefront
\bottomrule
\end{tabular*}
\end{table}

\paragraph{From eight index pairs to two K32 inputs.}
Each WIDE lane starts eight additions as it selects two
codewords. After three cycles of fill, eight lanes deliver
64 FP16 weights per cycle with continuous grants and a
ready consumer. At 500\,MHz this supplies 64\,GB/s of
on-chip weights before scaling. The Llama~2 7B RTL trace
delivers 57,344 weights in 896 issue cycles.

How much of this bandwidth reaches the MACs?
At B16, Vortex Auto selects LUF throughout. Its 160 lookup
ports can read up to 80 pairs of scalar operands per cycle, while
one K32 array input accepts 32 sums. WIDE supplies two K32
inputs with the same activation slice. Across all projection
cycles, useful delivery rises from 30.10 to 55.97 weights
per cycle (Table~\ref{tab:front}). Section~\ref{sec:absorb}
tests how much of this gain requires filling both inputs.

\paragraph{Sustained output under contention.}
For a stream of 16,384 packets, charging all three fill
cycles gives 63.99 weights per elapsed cycle. At 10\%
denials per group, synchronized denials leave 57.63 and
independent denials leave 42.02 (Figure~\ref{fig:front}).
The difference follows from the four groups advancing
together. Their joint grant probabilities are 0.9 and
$0.9^4$, respectively.

Functional RTL checks cover 85,024 packets, including an
exhaustive index grid on one image and streams with and
without gaps. For 13B and 70B, all 55,050,240 index pairs
across 840 projection images matched the binary16 reference
on all eight components.

\paragraph{Area of the delivery path.}
WIDE adds 0.01650\,mm$^2$ of digital logic and an estimated
0.00659\,mm$^2$ of sensing circuitry to existing SRAM.
The two-input path costs $2.13\times$ the area of our
single-input LUF implementation. Adding WIDE's front end,
output reordering and the net interface change to Vortex's
1.31125\,mm$^2$ logic budget gives 1.34211\,mm$^2$
(+2.35\%). An additional 32 scale
multipliers, if needed, raise the increase to 3.67\%.

\paragraph{Energy per eight weights.}
At the RTL's 4:1 column ratio, WIDE spends 8.60--8.78\%
more energy per K8 than our single-input LUF implementation
across the four models. The principal
cost is reading the two 192-bit codewords. On Llama~2 7B,
packing each into three words instead of four saves 14.16\%
at fixed six-bit carry groups. Enlarging the groups to eight
bits saves a further 0.27\%.

On that model, digital logic costs 6.311\,pJ per K8.
Disabling ordinary sense amplifiers saves 0.292\,pJ,
while joint sensing adds 0.493\,pJ of switching and
0.069\,pJ of leakage. With ordinary 64-bit read energy
$R$ and joint switching energy $J$, both in pJ, WIDE beats
the 12.112\,pJ single-input reference when
\begin{equation}
  6R+J < 6.023 .
\label{eq:localbudget}
\end{equation}
At the modeled $J$, parity occurs at 0.922\,pJ per read
(Figure~\ref{fig:constraints}c). The 2:1 organization falls
below this threshold and saves 5.73--5.90\% per K8
relative to the same reference.

\paragraph{SRAM response budget.}
At a 2\,ns clock period, WIDE's digital path leaves 656\,ps
for the SRAM and its interconnect during decoding. We compute
this budget from the latest command arrival and the data
return deadline with 5\,fF command loads and a 50\,ps return slew.

\subsection{Feeding the MAC array}
\label{sec:absorb}
\paragraph{Full-tile RTL replay.}
We replayed two contiguous layer-0 tiles at B16, the
$512\times5{,}120$ gate projection tile of 13B and the
$1{,}024\times8{,}192$ query tile of 70B. Both span the
full reduction dimension. The single-column RTL receives
predecoded weights in natural order. WIDE installs the
codebooks in 1,024 cycles and restores output order after
accumulation.
Both paths use 1,024 MACs.

With steady input, WIDE reduces the 13B tile from 92,443
to 53,131 cycles ($1.740\times$) and the 70B tile from
279,075 to 150,035 cycles ($1.860\times$). These totals
include the final partial-sum reads and output drain.
The dual interface adds 3,969 flip-flops and 1,164 two-input
multiplexers. The 12 runs and six dual-column replays of
permuted and repeated real rows (eight per tile, with scales)
had no mismatches or port conflicts. The checkers caught
injected errors.

\paragraph{Separating supply from consumption.}
Figure~\ref{fig:validation}a fixes installation and row order
across three modes on both tiles. Consider the 70B tile.
Sending 32 weights each cycle to one input takes 281,123
cycles. Sending 64 every other cycle to two inputs takes
280,851. At the same average supply, the second input
saves just 272 cycles. Feeding it every cycle alongside
the first saves another 130,816 cycles, reaching 150,035.
Both tiles retain the gain with periodic and random stalls.

\paragraph{Sustained delivery across stripes.}
A stripe of $N$ rows supplies $32N$ weights in $N/2$ issue
cycles plus 68 cycles for activation load, pipeline transit
and acceptance. Even with a full input queue, the resulting
rates are 50.57 and 56.50 weights per compute cycle.
Both tiles reach that plateau at 160 bits/cycle in replay
(Figure~\ref{fig:validation}b). The output still waits 557
and 1,112 cycles, respectively. By 640 bits/cycle both
waits vanish. Above the input plateau, a wider link can
shorten writeback but cannot fill the stripe boundaries.

\paragraph{Latency and issue interval.}
At B16 and 64\,GB/s, extending decoder latency from three
to five cycles at one packet per cycle leaves
$1.853$--$1.863\times$ Auto's projection throughput.
Keeping three cycles but issuing every other cycle gives
$0.993$--$0.995\times$. Extra latency costs two cycles
per stripe, whereas the slower issue rate adds a cycle
between successive packets.

Separately, with two stages per multiply and add, the array accepts
one packet per cycle under steady input and matches the
reference in six full-tile RTL replays. The extra 36 cycles
per stripe leave a modeled B16 projection speedup of
$1.751$--$1.761\times$ over Auto at 64\,GB/s.

\input{figures/batch-map}
\subsection{Testing the parallelism--reuse model}
\label{sec:prediction}
\paragraph{Does the per-pass cost matter?}
At 160, 256, 320, 640 and 1,024 bits/cycle, assuming a
$2\times$ speedup per pass disagrees with exhaustive search
on 26,686 of 238,080 width choices. Accounting for tiles in
Equation~(\wideRef{eq:payoff}{9}) leaves 71 errors. In all 71,
eight lanes save under 0.11\% of service cycles but cost up
to 0.29\% more projection cycles including transfers.

Across all 11 links, four models, 24 batches, 31 MAC
budgets and 16 tile limits, the bounds in
Section~\wideRef{sec:provisioning}{5} include transfers and
settle 523,435 of 523,776 choices. Searching the 341
overlaps recovers the exhaustive choice everywhere.

\paragraph{How much does packing the codebooks help?}
Each WIDE codeword occupies three of four 64-bit words.
For the eight-lane design, packing the installation stream
shortens loading but leaves the first win in
Table~\wideRef{tab:tiles}{1} at 150\,KiB. If the working
buffers can also use the spare 32\,KiB, the same tile fits
at 118\,KiB. Allocating buffers in whole 2\,KiB macros
moves these thresholds to 154 and 122\,KiB, respectively.

At B16 with 384 effective MACs, 320 bits/cycle and
128\,KiB total, reclaiming that space lets eight lanes
process 576 rows per tile. Keeping the original four-lane
choice would cost 12.80--14.71\% more projection cycles
across the four models. For the reserved and compact
24-bit layouts, predicted widths match event replay in
all 2,208 cases (574 distinct configuration pairs) across
four link widths.

In 279 separate tests near crossovers, the cycle estimate
matches replay on 277 width choices. At B1 and 76 bits/cycle
on Llama~2 7B and B16 and 83 bits/cycle on Mistral, it
favors eight lanes and replay favors four. Both trail Auto.

\paragraph{When does WIDE beat Vortex?}
The predicted first win over Auto is B8 with eight lanes
and B14 with four. Replay confirms all 16 predictions
across four models, both widths and two links (320 and 640
bits/cycle). At 320, 640 and 1,024 bits/cycle, all 280
frozen predictions correctly rank WIDE against Auto.
The 95th-percentile cycle error is 0.015863\% for 1,960
single-layer projections and 0.013705\% for all-layer totals
(Figure~\ref{fig:validation}c). In 18 further tile tests at
64--1,024 bits/cycle, the largest error is 0.06363\% on 13B
at 128 bits/cycle.

\paragraph{When should WIDE keep row scales on chip?}
In all 1,288 projections, each row shares one FP16 scale
across $S$ slices. For eight lanes we model a 2\,KiB
single-port buffer serving two scales per cycle in issue
order. Loading it once per tile per pass cuts $80nS$ to
$64nS$ bits in Equation~(\wideRef{eq:inputs}{11}).
The saved stalls must cover $n/2$ preload cycles.

At B16 with 1,024 MACs and 1,024-row tiles, the equations
and event replay select the same policy at all 38 link widths
on each model. All four favor retention at 154 bits/cycle
and streaming at 155. At 4\,GB/s
(64 bits/cycle), retention raises projection speedup over
Vortex Auto from $0.881$--$0.898\times$ to
$1.066$--$1.093\times$. At 64\,GB/s, streaming incurs no
input stalls and preloading costs 0.28--0.59\% more cycles.

\subsection{Projection throughput across batches}
At 64\,GB/s, all four models achieve at least $1.5\times$
the projection throughput of both full-batch Vortex policies
at 36 of 61 sizes (Figure~\ref{fig:batch-map}a).
These include B11--16 and all 30 tested sizes in B33--64.
WIDE also leads at B8--10. Vortex leads at the tested
sizes in B1--7 and B17--32. At B16, the two full-batch
policies agree and WIDE reaches $1.860$--$1.870\times$.

For Llama~2 7B, the same 6.476 billion weight positions
take 215.17 million cycles with Auto and 115.71 million
with WIDE. Counting each position once gives 30.10 and
55.97 useful weights per cycle. Multiplying by 16 requests
and dividing by 1,024 MACs gives 47.03\% and 87.45\%
utilization. The 99.46 million cycles saved here carry
through to the decode step.

\input{figures/constraints}

\paragraph{Batch reuse moves the crossover to B8.}
On Llama~2 7B, WIDE spends 115.71 million cycles
on projections at both B7 and B8. In MUF, Vortex builds tables from
activations. Its projection cost grows from 111.91 to
127.89 million cycles, crossing WIDE at B8.
At B15 Auto still builds these tables, while per-projection
selection uses LUF for all seven projections. WIDE's
speedups are $2.054$--$2.087\times$ and
$1.860$--$1.870\times$, respectively. Auto switches to LUF
at B16.

\paragraph{Equal pass costs, opposite crossovers.}
At B17 and B33, WIDE adds one pass. On the Llama~2 7B
query projection, each adds 512 issue and 68 fixed cycles
per 1,024-row tile and K32 stripe (Section~\wideRef{sec:provisioning}{5}).
Including transfers and drain, both increases average 584 cycles.

At B17, Auto adds just 16 cycles per tile and stripe.
WIDE's 502-cycle lead becomes a 66-cycle deficit. Across
models, WIDE delivers $0.940$--$0.942\times$ Auto's projection
throughput. At B33, Auto changes loop order. Its
$64\times64$ blocks take $32(B+64)=3{,}104$ array
cycles per tile and stripe, up 1,952 cycles from B32.
WIDE regains the lead at $1.770$--$1.778\times$ Auto's projection throughput, or
$1.508$--$1.531\times$ with per-projection selection.
Filling the third pass at B48 yields $2.043$--$2.053\times$
the throughput of both full-batch policies. At B64,
four full passes sustain $1.752$--$1.760\times$.

\paragraph{Kernel selection at low bandwidth.}
At B8 and 64 bits/cycle, WIDE delivers
$1.581$--$1.606\times$ the throughput of Auto. All four models switch every
projection to LUF when given the choice, reversing the
result to $0.838$--$0.850\times$. Widening the link to
128 bits/cycle raises the latter ratio to
$1.577$--$1.604\times$, but at 1,024 bits/cycle it falls
back to $1.096$--$1.113\times$. Once WIDE saturates
both inputs, Vortex benefits more from additional bandwidth.
Figure~\ref{fig:batch-map}c shows the minimum projection speedup
across the four models.

\subsection{Bank capacity and interference}
\label{sec:share}
\paragraph{Slot placement.}
Moving 16\,KiB from the first group to the last changes
the allocation from four equal shares to 16/32/32/48\,KiB.
The first group now serves one index pair per cycle. The spare
slot in the last group cannot supply the missing K32
components. The four-lane mapping delivers
$0.993$--$0.995\times$ the B16 projection throughput of Auto (Figure~\ref{fig:constraints}b).

\input{data/models}
\begin{table*}[t]
\caption{From projection time to a decode step at B16 and 64\,GB/s. V denotes Vortex Auto and W denotes WIDE.
Both use the same attention time $A$ for 16 independent FP16 histories. Cycles are in millions across all layers.
Both full-batch Vortex policies choose lookup-first throughout. Step energy includes DRAM and chip costs.}
\label{tab:models}
\centering\small
\begin{tabular*}{\textwidth}{@{\extracolsep{\fill}}lrrrrrrrrrr@{}}
\toprule
&\multicolumn{3}{c}{Projections} & Attention &\multicolumn{3}{c}{Step throughput (tokens/s)}
&\multicolumn{3}{c}{Step energy (J)}\\
\cmidrule(lr){2-4}\cmidrule(lr){5-5}\cmidrule(lr){6-8}\cmidrule(lr){9-11}
Model & V & W & Speedup ($\times$) & $A$ & V & W & Speedup ($\times$) & V & W & Saved (\%)\\
\midrule
\widemodels
\bottomrule
\end{tabular*}
\end{table*}

\paragraph{Reloads and grant denials.}
At B16, reinstalling all eight slots at every tile boundary
yields $1.841$--$1.860\times$ Auto. Reloads occur between
tiles, whereas a denied grant can stall any packet.
With 10\% denial
per group, the joint grant rate is 90\% when denials coincide,
65.61\% when independent and 60\% when staggered. Including
reloads, the respective B16 gains are $1.679$--$1.695\times$,
$1.265$--$1.273\times$ and $1.166$--$1.173\times$.
Independent 64-cycle bursts yield $1.249$--$1.254\times$.
The independent joint grant rate of 65.61\% exceeds the
B16 break-even range (50.44--50.58\%) and falls below the
B8 range (88.62--90.20\%) derived in
Section~\wideRef{sec:provisioning}{5} for resident codebooks.
With reloads, B8 yields $0.745$--$0.757\times$ Auto. Even
with resident codebooks, 5\% independent denials erase the lead (Figure~\ref{fig:constraints}a).

\input{figures/energy-power}
\paragraph{Fewer grants on a narrow link.}
At B16 and 80 bits/cycle, four lanes narrowly beat eight
on a quiet link. Both widths need the same four grants per
issue. On Llama~2 7B, eight lanes reduce the number of joint
advances from 202.97 to 101.79 million. With 10\% independent
denials, eight lanes deliver $1.426$--$1.441\times$ the
throughput of four lanes and $0.935$--$0.954\times$ that
of Auto. Width selection and the decision to use WIDE
therefore have distinct thresholds.

\paragraph{Frequency sensitivity.}
Keeping the link at 64\,GB/s and Vortex at 500\,MHz,
a 320\,MHz WIDE achieves $1.190$--$1.197\times$ Auto's B16
projection throughput. At 250\,MHz the ratio falls to
$0.930$--$0.935\times$.

\subsection{Decode steps with independent KV histories}
At 64\,GB/s WIDE accelerates all four models at 39 of
61 batch sizes. At 37 sizes it also lowers step energy
against both Auto and full-batch per-projection selection.
The time saved on projections carries through to the step.
The speedup depends on how much time attention takes
(Figure~\ref{fig:batch-map}b). Writing $P_V$ and $P_W$
for the two projection times gives
\[
 S_{\rm step}=1+\frac{P_V-P_W}{P_W+A}.
\]

\paragraph{Why the four models separate.}
On Llama~2 7B at B16, the projected $1.860\times$ gain
on the linear layers becomes $1.188\times$ for the step
(Table~\ref{tab:models}). Each of 16 sequences has its own
32 KV heads. Reading just the 1,024 historical positions
moves 8.59\,GB, requiring at least 67.11 million cycles.
Even if that transfer were the entire attention cost, step
speedup could reach only $1.544\times$ at the same projection
times. The serial schedule spends 413.78 million cycles on
attention, 78\% of WIDE's step. On 70B, eight KV heads
serve 64 query heads, and the larger projections dominate.
Attention takes 18\% of the step and speedup reaches
$1.716\times$.

\paragraph{Energy across the sweep.}
Summing joules for one step at each of 61 sizes
(1,969 tokens per model), WIDE saves 3.38--8.83\%
against Auto and 3.05--8.19\% against per-projection
selection. At B8, WIDE is faster but uses 9.01--19.57\%
more energy. On Llama~2 7B, traffic and DRAM background
save 0.173\,J together, below the 0.620\,J increase
elsewhere (Figure~\ref{fig:energy-power}a).

At B16, WIDE transfers 2.54--8.89\% more bits and saves
4.68--13.10\% per step against Auto. For Llama~2 7B the
extra traffic costs 0.0267\,J. Earlier completion saves
0.3991\,J of DRAM background energy and the remaining
terms save 0.0405\,J. Switching to the 2:1 read estimate
changes savings from 4.68\% to 4.70\%. Equalizing DRAM
background energy and removing Vortex's partial-sum
round trip at fixed runtimes brings all four models
within 0.07\% of energy parity.

\paragraph{Full passes at B48 and B64.}
At B48 the three passes are full. Against both full-batch
policies WIDE achieves $1.228$--$1.867\times$ step throughput
and saves 12.25--29.73\% per step. Against Auto, traffic falls
by 30.13--62.95\%. On Llama~2 7B the transfer and background
terms save 1.390 and 1.451\,J, respectively.
At B64, four full passes yield $1.164$--$1.626\times$
Auto's step throughput and save 8.13--21.21\% per step.

\paragraph{Power caps and kernel choice.}
At B13 and 6\,W, retaining Vortex's fastest uncapped
schedule gives WIDE a $1.093$--$1.254\times$ speedup.
Reselecting the kernels under the cap changes the ratio
to $0.978$--$0.990\times$ (Figure~\ref{fig:energy-power}b).
At 8\,W and B16, WIDE achieves $1.188$--$1.270\times$
the fastest policy's throughput and saves 4.68--6.03\%
against the lowest-energy policy (Figure~\ref{fig:energy-power}c).
At B48 these ranges rise to $1.228$--$1.382\times$ and
12.25--24.01\%.

%% file: data/projection.tex
\newcommand{\wideprojection}{%
Useful weights/cycle & 30.10 & 55.97\\
MAC utilization & 47.03\% & 87.45\%\\
Projection cycles (M) & 215.17 & 115.71\\%
}

%% file: data/front.tex
\newcommand{\widefront}{%
Weights/cycle & 32 & 64\\
Latency (cycles) & 2 & 3\\
Digital logic & 0.01084 & 0.01650\\
Added sensing & 0.00000 & 0.00659\\
Local area & 0.01084 & 0.02309\\
pJ/K8, 4:1 & 12.112 & 13.161\\
pJ/K8, 2:1 & 12.112 & 11.405\\%
}

%% file: figures/batch-map.tex
\begin{figure*}[t]
\centering
\includegraphics[width=\textwidth]{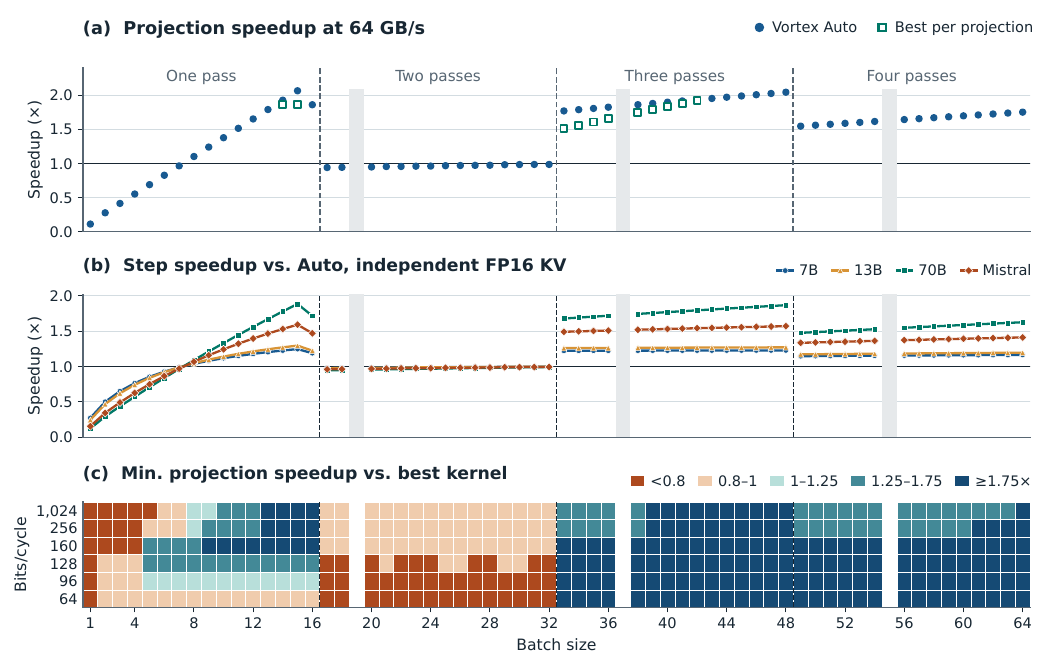}
\caption{From projection speedup to step speedup at the original batch size.
(a) Median and range over four models. Squares mark where per-projection kernel selection changes the result
relative to Auto. (b) Each model adds its own attention time
to both projection schedules, with private FP16 keys and values for each sequence.
(c) Minimum projection speedup across models against full-batch per-projection selection.
Vertical rules mark pass boundaries. B19, B37 and B55 are held out.}
\Description{All models are faster at B8 through B16 and at the tested sizes above B32 at 64 GB/s.
The gap between models grows after including attention.}
\label{fig:batch-map}
\end{figure*}

%% file: figures/constraints.tex
\begin{figure*}[t]
\centering
\includegraphics[width=\textwidth]{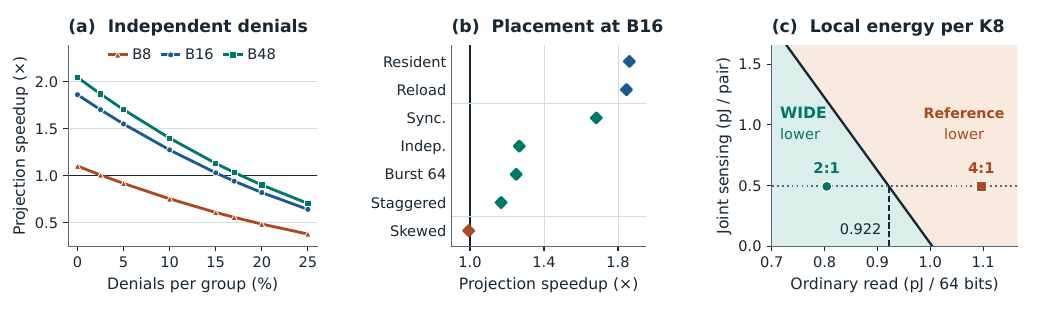}
\caption{Sensitivity to shared SRAM and local read cost.
(a) Resident codebooks with independent per-group denials. (b) B16 with balanced slots retained or reloaded at every
tile boundary within a projection. The middle four rows add 10\% denials per group to reloading. The last row
redistributes the same 128\,KiB unevenly with no denials. Both panels compare projection time with Auto and show four-model medians and ranges.
(c) Local energy per eight unscaled weights on Llama~2 7B. Our single-input LUF reference uses 16-bit reads.
Markers show two column-multiplexing models for WIDE at the same sensing cost.}
\Description{B8 loses at lower denial rates than B16. A missing bank slot eliminates the second column.
The two column-multiplexing estimates fall on opposite sides of the energy boundary.}
\label{fig:constraints}
\end{figure*}

%% file: data/models.tex
\newcommand{\widemodels}{%
Llama 2 7B & 215.17 & 115.71 & 1.860 & 413.78 & 12.72 & 15.11 & 1.188 & 8.817 & 8.404 & 4.68\\
Llama 2 13B & 421.70 & 226.42 & 1.862 & 646.53 & 7.49 & 9.16 & 1.224 & 14.913 & 14.098 & 5.47\\
Llama 2 70B & 2,272.83 & 1,215.71 & 1.870 & 260.97 & 3.16 & 5.42 & 1.716 & 33.982 & 29.530 & 13.10\\
Mistral 7B & 231.75 & 124.49 & 1.862 & 103.85 & 23.84 & 35.04 & 1.470 & 4.579 & 4.132 & 9.76\\%
}

%% file: figures/energy-power.tex
\begin{figure*}[t]
\centering
\includegraphics[width=\textwidth]{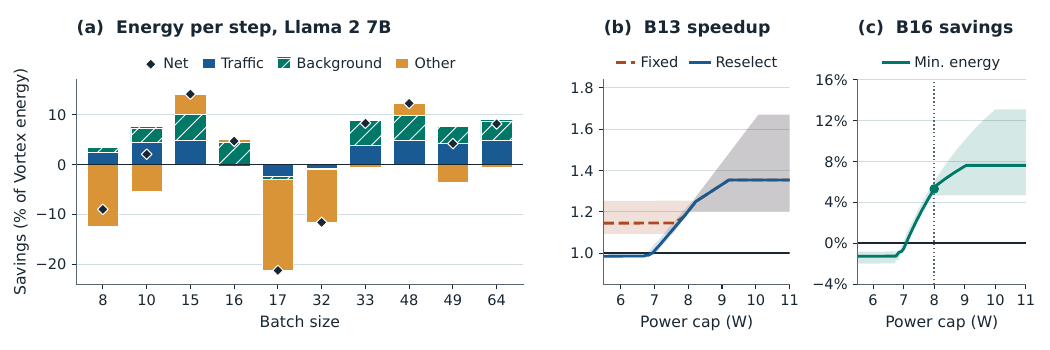}
\caption{Where the energy goes. (a) Contributions to step savings relative to Vortex Auto. Each bar segment is a signed
percentage of Vortex step energy. The diamond is their sum. (b) B13 speedup when Vortex retains its fastest uncapped policy
or chooses again under each cap. (c) B16 savings against the minimum-energy full-batch policy at the same cap.
Curves give the four-model median and bands the range. The dotted line marks 8\,W.}
\Description{At B16 background time accounts for most savings. At B13, recomputing the fastest schedule under 6 watts reverses the speedup.
All four models save energy at B16 under an 8 watt cap.}
\label{fig:energy-power}
\end{figure*}

%% file: sections/related.tex
\section{Related Work}
\label{sec:related}

The value selected by an index determines which work can
be shared across requests. With fixed AQLM indices~\cite{aqlm}
and different activations $x$ and $x'$, a reconstructed
weight serves both requests. A dot product depends on the
activation. Table~\ref{tab:lookup} classifies six paths by
this distinction.

\begin{table}[t]
\caption{What crosses the lookup or reconstruction boundary.
The last column asks whether changing the activation can
change the value passed on, with weights and indices fixed.
VQACC refers to its evaluated AQLM-1 configuration.}
\label{tab:lookup}
\centering\small
\begin{tabular*}{\columnwidth}{@{\extracolsep{\fill}}llc@{}}
\toprule
Path & Value passed on & Uses $x$?\\
\midrule
EVA~\cite{eva} & Selected dot products & Yes\\
Vortex MUF~\cite{vortex} & Selected partial sums & Yes\\
SAIL~\cite{sail} & GEMV results & Yes\\
\midrule
VQACC~\cite{vqacc} & Aligned FP16 operands & No\\
Vortex LUF~\cite{vortex} & Sum after lookup, one K32 & No\\
\textbf{WIDE} & SRAM-initiated sum, two K32s & No\\
\bottomrule
\end{tabular*}
\end{table}

\subsection{Product and weight lookup}

\paragraph{Selecting a product.}
EVA~\cite{eva} computes dot products of inputs with the
codebook, then arranges the resulting buffer for conflict-free
lookups. CodeGEMM~\cite{codegemm} gathers partial sums from a
table of centroid--activation products. Vortex MUF~\cite{vortex}
accumulates contributions from successive codebooks.
All three exploit reuse across output rows for one $x$,
which helps explain MUF's advantage at B1.

Other lookup engines change the operands used to address
the table. T-MAC~\cite{tmac} and LUT Tensor Core~\cite{luttc}
use low-bit weight patterns to select combinations of
activations. LUT-LLM~\cite{lutllm} quantizes both operands
and uses two-dimensional lookups. Even when such a table is
static, the selected product depends on the input.

\paragraph{Selecting a weight.}
Vortex LUF~\cite[Sections 4.1 and 4.5]{vortex} and WIDE
both reuse reconstructed vectors across requests.
At B16 with the default link, both Vortex Auto and
per-projection selection use LUF in all seven projections.
WIDE fuses selection and carry generation in SRAM and
streams two reconstructed segments directly to fixed
array inputs.

\subsection{From bank layout to array inputs}

\paragraph{Matching the consumer.}
VQACC~\cite[Section III and Table II]{vqacc} places codebooks
and indices in an existing dual-port weight buffer. It stripes
a vector across adjacent banks, reverses the placement and
rotates the bank outputs to match a systolic wavefront.
Its evaluated AQLM-1 case uses one index per eight
weights. VQACC can hold different codebooks for distinct
tensor regions. In WIDE, the second index supplies
another operand for the \emph{same} eight positions.
Every lane must therefore align two reads before it
can supply any of those weights.

In WIDE, the two addresses can change without changing
the destination of any component. Four groups each contribute
eight weights to each of two output rows. The array accepts
those rows in their scheduled order, reuses the same activation
segment for both and retains partial sums in that order.
The compiler pairs rows offline and schedules the final
reads so that only completed outputs return to logical row
order (Section~\wideRef{sec:delivery}{4}). ReDas~\cite{redas}
can reshape a systolic array dynamically. WIDE uses a fixed
split so that neither index controls routing.

\paragraph{Where to expand compressed data.}
FLUTE~\cite{flute} repacks weights offline and
replicates lookup tables in GPU shared memory.
VQ-LLM~\cite{vqllm} distributes entries across registers,
shared memory and global memory for fused GPU kernels.
WIDE reserves a complete pair of codebooks per lane.
A slot in one group cannot replace a missing slot in
another. Moving 16\,KiB between two of the four groups
halves the number of complete streams at the same
128\,KiB total (Section~\wideRef{sec:share}{7.5}).

Huff-LLM~\cite{huff} keeps weights compressed in on-chip
buffers. Ecco~\cite{ecco} pipelines parallel Huffman
decoding for LLM cache data. Decompresso~\cite{decompresso}
lays out compressed segments across banks in consumption
order and decodes at consumer ports. WIDE exploits the same knowledge
of access order to schedule index pairs. A codeword can
participate in many sums, so the compiler places it once
per lane at the point of addition. The cost is one
installation per projection plus repeated index traffic
on later passes.

\subsection{In-memory lookup and arithmetic}

\paragraph{Lookup and accumulation.}
BFree~\cite{bfree} couples subarray lookup tables to local
compute engines. LoCaLUT~\cite{localut} uses DRAM capacity
to pack several MACs into one lookup. PALUTE~\cite{palute}
builds tables from token values for in-DRAM queries and
bank-level accumulation. VQT-CiM~\cite{vqtcim} turns
operations on quantized attention keys and values into
matrix--vector products with resident codebooks.

SAIL~\cite{sail} attaches compute SRAM to LLC slices, distributes an input
vector to those arrays and performs LUT-based GEMV there.
SAIL can reuse cached weights across requests while
returning results specific to each input. In WIDE, the
accelerator receives a weight segment once, scales it and
uses it for both $x$ and $x'$. Keeping the dot product
there requires a wide path out of the cache. At full
issue that path carries 1,024 weight bits per cycle
plus scale tags.

\paragraph{Bit-parallel arithmetic.}
Compute Caches~\cite{compute} performs logic on cache
bitlines. Neural Cache~\cite{neural} uses a transposed
layout for bit-serial arithmetic. BLADE~\cite{blade}
combines local wordline groups with carry logic.
Lee et al.~\cite{lee} demonstrate bit-parallel SRAM
addition, and R-SRAM~\cite{rsram} supports in-array AND
and NOR. WIDE must apply these operations to bits of
equal significance under two independent selections.
For example, physical addresses 137 and 92 in Section~\wideRef{sec:reconstruction}{3}
place bit 63 in columns 253 and 252, respectively.
Combining equal column numbers would add the wrong bits.
Selecting each phase first preserves the pairing for every
index combination.

PipeIMC~\cite{pipeimc} overlaps the memory phase of one
operation with calculation for another. In WIDE the
arrays finish their work once the column logic registers
the sums. The next index pair can enter while earlier
sums undergo magnitude conversion and rounding.

\subsection{Sizing the delivery path}
DECA~\cite{deca} overlaps near-core tile decompression
with AMX execution. Its Roof-Surface model bounds tile
throughput by memory, vector and matrix rates. Vortex
models when to switch between LUF and MUF~\cite{vortex}.
At B16 with 512 MACs, WIDE's second column halves issue
cycles per pass but doubles index traffic. Our model
captures repeated passes and tile space lost to codebook
replication (Section~\wideRef{sec:provisioning}{5}).

%% file: sections/conclusion.tex
\section{Conclusion}
\label{sec:conclusion}

WIDE fuses codeword selection with the first step of
bit-parallel addition in SRAM. Each pair of AQLM indices
starts eight additions where the codebooks reside.
Four bank groups route the results to two array inputs
that share an activation slice. With continuous grants
and a ready consumer, the three-stage RTL pipeline
sustains 64 FP16 weights per cycle after fill.

On the 70B query tile, a second array input at fixed supply
saves 272 cycles. Feeding both inputs every cycle saves
another 130,816. At B16 with 1,024 MACs and 64\,GB/s, WIDE
achieves $1.860$--$1.870\times$ the projection throughput
of Vortex Auto. Including independent attention histories
gives $1.188$--$1.716\times$ step throughput and
4.68--13.10\% lower step energy across four models.

Widening pays when faster passes outweigh lost reuse.
At B16 with 1,024-row tiles and 320 bits/cycle, the model
favors eight lanes at 384 and 1,024 effective MACs on all
four models. At 512 MACs, four lanes win in one pass
with half the codebook storage.
Future work could extend the model to choose four or eight
lanes for each pass based on the remaining request count
and the cost of switching widths.

%% file: main.bbl

\begin{thebibliography}{37}


\ifx \showCODEN    \undefined \def \showCODEN     #1{\unskip}     \fi
\ifx \showISBNx    \undefined \def \showISBNx     #1{\unskip}     \fi
\ifx \showISBNxiii \undefined \def \showISBNxiii  #1{\unskip}     \fi
\ifx \showISSN     \undefined \def \showISSN      #1{\unskip}     \fi
\ifx \showLCCN     \undefined \def \showLCCN      #1{\unskip}     \fi
\ifx \shownote     \undefined \def \shownote      #1{#1}          \fi
\ifx \showarticletitle \undefined \def \showarticletitle #1{#1}   \fi
\ifx \showURL      \undefined \def \showURL       {\relax}        \fi
\providecommand\bibfield[2]{#2}
\providecommand\bibinfo[2]{#2}
\providecommand\natexlab[1]{#1}
\providecommand\showeprint[2][]{arXiv:#2}

\bibitem[Aga et~al\mbox{.}(2017)]%
        {compute}
\bibfield{author}{\bibinfo{person}{Shaizeen Aga}, \bibinfo{person}{Supreet
  Jeloka}, \bibinfo{person}{Arun Subramaniyan}, \bibinfo{person}{Satish
  Narayanasamy}, \bibinfo{person}{David Blaauw}, {and}
  \bibinfo{person}{Reetuparna Das}.} \bibinfo{year}{2017}\natexlab{}.
\newblock \showarticletitle{{Compute Caches}}. In
  \bibinfo{booktitle}{\emph{2017 IEEE International Symposium on High
  Performance Computer Architecture (HPCA)}}. \bibinfo{publisher}{IEEE},
  \bibinfo{address}{Piscataway, NJ, USA}, \bibinfo{pages}{481--492}.
\newblock
\href{https://doi.org/10.1109/HPCA.2017.21}{doi:\nolinkurl{10.1109/HPCA.2017.21}}


\bibitem[Balasubramonian et~al\mbox{.}(2017)]%
        {cacti}
\bibfield{author}{\bibinfo{person}{Rajeev Balasubramonian},
  \bibinfo{person}{Andrew~B. Kahng}, \bibinfo{person}{Naveen Muralimanohar},
  \bibinfo{person}{Ali Shafiee}, {and} \bibinfo{person}{Vaishnav Srinivas}.}
  \bibinfo{year}{2017}\natexlab{}.
\newblock \showarticletitle{{CACTI} 7: New Tools for Interconnect Exploration
  in Innovative Off-Chip Memories}.
\newblock \bibinfo{journal}{\emph{ACM Transactions on Architecture and Code
  Optimization}} \bibinfo{volume}{14}, \bibinfo{number}{2}, Article
  \bibinfo{articleno}{14} (\bibinfo{year}{2017}), \bibinfo{numpages}{25}~pages.
\newblock
\href{https://doi.org/10.1145/3085572}{doi:\nolinkurl{10.1145/3085572}}


\bibitem[Cheng et~al\mbox{.}(2025)]%
        {ecco}
\bibfield{author}{\bibinfo{person}{Feng Cheng}, \bibinfo{person}{Cong Guo},
  \bibinfo{person}{Chiyue Wei}, \bibinfo{person}{Junyao Zhang},
  \bibinfo{person}{Changchun Zhou}, \bibinfo{person}{Edward Hanson},
  \bibinfo{person}{Jiaqi Zhang}, \bibinfo{person}{Xiaoxiao Liu},
  \bibinfo{person}{Hai Li}, {and} \bibinfo{person}{Yiran Chen}.}
  \bibinfo{year}{2025}\natexlab{}.
\newblock \showarticletitle{{Ecco: Improving Memory Bandwidth and Capacity for
  LLMs via Entropy-Aware Cache Compression}}. In
  \bibinfo{booktitle}{\emph{Proceedings of the 52nd Annual International
  Symposium on Computer Architecture}}. \bibinfo{publisher}{ACM},
  \bibinfo{address}{New York, NY, USA}, \bibinfo{pages}{793--807}.
\newblock
\href{https://doi.org/10.1145/3695053.3731024}{doi:\nolinkurl{10.1145/3695053.3731024}}


\bibitem[Cui et~al\mbox{.}(2026)]%
        {pipeimc}
\bibfield{author}{\bibinfo{person}{Yikai Cui}, \bibinfo{person}{Renhao Fan},
  \bibinfo{person}{Weike Li}, \bibinfo{person}{Mingzhao Li},
  \bibinfo{person}{Mingyu Wang}, {and} \bibinfo{person}{Zhaolin Li}.}
  \bibinfo{year}{2026}\natexlab{}.
\newblock \showarticletitle{{PipeIMC: A Pipelined In-SRAM Computing
  Architecture}}. In \bibinfo{booktitle}{\emph{2026 ACM/IEEE 53rd Annual
  International Symposium on Computer Architecture (ISCA)}}.
  \bibinfo{publisher}{IEEE}, \bibinfo{address}{Piscataway, NJ, USA},
  \bibinfo{pages}{402--415}.
\newblock
\href{https://doi.org/10.1109/ISCA66397.2026.00042}{doi:\nolinkurl{10.1109/ISCA66397.2026.00042}}


\bibitem[Dangi et~al\mbox{.}(2026)]%
        {decompresso}
\bibfield{author}{\bibinfo{person}{Pranav Dangi}, \bibinfo{person}{Supun
  Kuruppu}, \bibinfo{person}{Aritra Bagchi}, \bibinfo{person}{Bai Zhenyu},
  {and} \bibinfo{person}{Tulika Mitra}.} \bibinfo{year}{2026}\natexlab{}.
\newblock \bibinfo{title}{Accelerating Tiled Programs with Lazy Hardware
  (De)compression}.
\newblock \bibinfo{howpublished}{arXiv:2612.18027}.
\newblock
\href{https://doi.org/10.48550/arXiv.2612.18027}{doi:\nolinkurl{10.48550/arXiv.2612.18027}}


\bibitem[Duan et~al\mbox{.}(2026)]%
        {eva}
\bibfield{author}{\bibinfo{person}{Bowen Duan}, \bibinfo{person}{Cong Guo},
  \bibinfo{person}{Chiyue Wei}, \bibinfo{person}{Haoxuan Shan},
  \bibinfo{person}{Yuzhe Fu}, \bibinfo{person}{Xinhua Chen},
  \bibinfo{person}{Yifan Xu}, \bibinfo{person}{Ziyue Zhang},
  \bibinfo{person}{Changchun Zhou}, \bibinfo{person}{Hai Li}, {and}
  \bibinfo{person}{Yiran Chen}.} \bibinfo{year}{2026}\natexlab{}.
\newblock \showarticletitle{{EVA: Accelerating LLM Decoding via an Efficient
  Vector Quantization Architecture}}. In \bibinfo{booktitle}{\emph{2026
  ACM/IEEE 53rd Annual International Symposium on Computer Architecture
  (ISCA)}}. \bibinfo{publisher}{IEEE}, \bibinfo{address}{Piscataway, NJ, USA},
  \bibinfo{pages}{1351--1367}.
\newblock
\href{https://doi.org/10.1109/ISCA66397.2026.00102}{doi:\nolinkurl{10.1109/ISCA66397.2026.00102}}


\bibitem[Eckert et~al\mbox{.}(2018)]%
        {neural}
\bibfield{author}{\bibinfo{person}{Charles Eckert}, \bibinfo{person}{Xiaowei
  Wang}, \bibinfo{person}{Jingcheng Wang}, \bibinfo{person}{Arun Subramaniyan},
  \bibinfo{person}{Ravi Iyer}, \bibinfo{person}{Dennis Sylvester},
  \bibinfo{person}{David Blaauw}, {and} \bibinfo{person}{Reetuparna Das}.}
  \bibinfo{year}{2018}\natexlab{}.
\newblock \showarticletitle{{Neural Cache: Bit-Serial In-Cache Acceleration of
  Deep Neural Networks}}. In \bibinfo{booktitle}{\emph{2018 ACM/IEEE 45th
  Annual International Symposium on Computer Architecture (ISCA)}}.
  \bibinfo{publisher}{IEEE}, \bibinfo{address}{Piscataway, NJ, USA},
  \bibinfo{pages}{383--396}.
\newblock
\href{https://doi.org/10.1109/ISCA.2018.00040}{doi:\nolinkurl{10.1109/ISCA.2018.00040}}


\bibitem[Egiazarian et~al\mbox{.}(2024)]%
        {aqlm}
\bibfield{author}{\bibinfo{person}{Vage Egiazarian}, \bibinfo{person}{Andrei
  Panferov}, \bibinfo{person}{Denis Kuznedelev}, \bibinfo{person}{Elias
  Frantar}, \bibinfo{person}{Artem Babenko}, {and} \bibinfo{person}{Dan
  Alistarh}.} \bibinfo{year}{2024}\natexlab{}.
\newblock \showarticletitle{Extreme Compression of Large Language Models via
  Additive Quantization}. In \bibinfo{booktitle}{\emph{Proceedings of the 41st
  International Conference on Machine Learning}}
  \emph{(\bibinfo{series}{Proceedings of Machine Learning Research},
  Vol.~\bibinfo{volume}{235})}. \bibinfo{publisher}{PMLR},
  \bibinfo{address}{Vienna, Austria}, \bibinfo{pages}{12284--12303}.
\newblock
\urldef\tempurl%
\url{https://proceedings.mlr.press/v235/egiazarian24a.html}
\showURL{%
\tempurl}


\bibitem[Frantar et~al\mbox{.}(2023)]%
        {gptq}
\bibfield{author}{\bibinfo{person}{Elias Frantar}, \bibinfo{person}{Saleh
  Ashkboos}, \bibinfo{person}{Torsten Hoefler}, {and} \bibinfo{person}{Dan
  Alistarh}.} \bibinfo{year}{2023}\natexlab{}.
\newblock \showarticletitle{{GPTQ: Accurate Post-Training Quantization for
  Generative Pre-trained Transformers}}. In \bibinfo{booktitle}{\emph{The
  Eleventh International Conference on Learning Representations}}.
  \bibinfo{publisher}{OpenReview.net}, \bibinfo{address}{Kigali, Rwanda},
  \bibinfo{numpages}{16}~pages.
\newblock
\urldef\tempurl%
\url{https://openreview.net/forum?id=tcbBPnfwxS}
\showURL{%
\tempurl}


\bibitem[Gerogiannis et~al\mbox{.}(2025)]%
        {deca}
\bibfield{author}{\bibinfo{person}{Gerasimos Gerogiannis},
  \bibinfo{person}{Stijn Eyerman}, \bibinfo{person}{Evangelos Georganas},
  \bibinfo{person}{Wim Heirman}, {and} \bibinfo{person}{Josep Torrellas}.}
  \bibinfo{year}{2025}\natexlab{}.
\newblock \showarticletitle{{DECA: A Near-Core LLM Decompression Accelerator
  Grounded on a 3D Roofline Model}}. In \bibinfo{booktitle}{\emph{Proceedings
  of the 58th IEEE/ACM International Symposium on Microarchitecture}}.
  \bibinfo{publisher}{ACM}, \bibinfo{address}{New York, NY, USA},
  \bibinfo{pages}{184--200}.
\newblock
\href{https://doi.org/10.1145/3725843.3756073}{doi:\nolinkurl{10.1145/3725843.3756073}}


\bibitem[Guo et~al\mbox{.}(2024)]%
        {flute}
\bibfield{author}{\bibinfo{person}{Han Guo}, \bibinfo{person}{William Brandon},
  \bibinfo{person}{Radostin Cholakov}, \bibinfo{person}{Jonathan Ragan-Kelley},
  \bibinfo{person}{Eric~P. Xing}, {and} \bibinfo{person}{Yoon Kim}.}
  \bibinfo{year}{2024}\natexlab{}.
\newblock \showarticletitle{{Fast Matrix Multiplications for Lookup
  Table-Quantized LLMs}}. In \bibinfo{booktitle}{\emph{Findings of the
  Association for Computational Linguistics: EMNLP 2024}}.
  \bibinfo{publisher}{Association for Computational Linguistics},
  \bibinfo{address}{Miami, Florida, USA}, \bibinfo{pages}{12419--12433}.
\newblock
\href{https://doi.org/10.18653/v1/2024.findings-emnlp.724}{doi:\nolinkurl{10.18653/v1/2024.findings-emnlp.724}}


\bibitem[Guthaus et~al\mbox{.}(2016)]%
        {openram}
\bibfield{author}{\bibinfo{person}{Matthew~R. Guthaus},
  \bibinfo{person}{James~E. Stine}, \bibinfo{person}{Samira Ataei},
  \bibinfo{person}{Brian Chen}, \bibinfo{person}{Bin Wu}, {and}
  \bibinfo{person}{Mehedi Sarwar}.} \bibinfo{year}{2016}\natexlab{}.
\newblock \showarticletitle{{OpenRAM: An Open-Source Memory Compiler}}. In
  \bibinfo{booktitle}{\emph{Proceedings of the 35th International Conference on
  Computer-Aided Design}}. \bibinfo{publisher}{ACM}, \bibinfo{address}{New
  York, NY, USA}, \bibinfo{pages}{1--6}.
\newblock
\href{https://doi.org/10.1145/2966986.2980098}{doi:\nolinkurl{10.1145/2966986.2980098}}


\bibitem[Han et~al\mbox{.}(2024)]%
        {redas}
\bibfield{author}{\bibinfo{person}{Meng Han}, \bibinfo{person}{Liang Wang},
  \bibinfo{person}{Limin Xiao}, \bibinfo{person}{Tianhao Cai},
  \bibinfo{person}{Zeyu Wang}, \bibinfo{person}{Xiangrong Xu}, {and}
  \bibinfo{person}{Chenhao Zhang}.} \bibinfo{year}{2024}\natexlab{}.
\newblock \showarticletitle{{ReDas}: A Lightweight Architecture for Supporting
  Fine-Grained Reshaping and Multiple Dataflows on Systolic Array}.
\newblock \bibinfo{journal}{\emph{IEEE Trans. Comput.}} \bibinfo{volume}{73},
  \bibinfo{number}{8} (\bibinfo{year}{2024}), \bibinfo{pages}{1997--2011}.
\newblock
\href{https://doi.org/10.1109/TC.2024.3398500}{doi:\nolinkurl{10.1109/TC.2024.3398500}}


\bibitem[Hassan et~al\mbox{.}(2026)]%
        {rsram}
\bibfield{author}{\bibinfo{person}{Eman Hassan}, \bibinfo{person}{K.~M.~Shadid
  Hassan}, \bibinfo{person}{Shaymaa Elshahaby}, {and} \bibinfo{person}{Baker
  Mohammad}.} \bibinfo{year}{2026}\natexlab{}.
\newblock \showarticletitle{Reconfigurable In-Memory Computing Using Standard
  {6T SRAM} for {BCAM}, {TCAM}, Similarity Indexing, and Logic-in-Memory
  Operations}.
\newblock \bibinfo{journal}{\emph{IEEE Journal on Emerging and Selected Topics
  in Circuits and Systems}} \bibinfo{volume}{16}, \bibinfo{number}{2}
  (\bibinfo{year}{2026}), \bibinfo{pages}{188--202}.
\newblock
\href{https://doi.org/10.1109/JETCAS.2026.3690750}{doi:\nolinkurl{10.1109/JETCAS.2026.3690750}}


\bibitem[He et~al\mbox{.}(2026)]%
        {lutllm}
\bibfield{author}{\bibinfo{person}{Zifan He}, \bibinfo{person}{Shengyu Ye},
  \bibinfo{person}{Rui Ma}, \bibinfo{person}{Yang Wang}, {and}
  \bibinfo{person}{Jason Cong}.} \bibinfo{year}{2026}\natexlab{}.
\newblock \showarticletitle{{LUT-LLM}: Efficient Language Model Inference with
  Memory-Based Computations on {FPGAs}}. In \bibinfo{booktitle}{\emph{IEEE
  International Symposium on Field-Programmable Custom Computing Machines}}.
  \bibinfo{publisher}{IEEE}, \bibinfo{address}{Piscataway, NJ, USA},
  \bibinfo{pages}{109--118}.
\newblock
\href{https://doi.org/10.1109/FCCM68464.2026.00027}{doi:\nolinkurl{10.1109/FCCM68464.2026.00027}}


\bibitem[Hong et~al\mbox{.}(2026)]%
        {localut}
\bibfield{author}{\bibinfo{person}{Junguk Hong}, \bibinfo{person}{Changmin
  Shin}, \bibinfo{person}{Sukjin Kim}, \bibinfo{person}{Si~Ung Noh},
  \bibinfo{person}{Taehee Kwon}, \bibinfo{person}{Seongyeon Park},
  \bibinfo{person}{Hanjun Kim}, \bibinfo{person}{Youngsok Kim}, {and}
  \bibinfo{person}{Jinho Lee}.} \bibinfo{year}{2026}\natexlab{}.
\newblock \showarticletitle{{LoCaLUT}: Harnessing Capacity-Computation
  Tradeoffs for {LUT}-Based Inference in {DRAM-PIM}}. In
  \bibinfo{booktitle}{\emph{2026 IEEE International Symposium on High
  Performance Computer Architecture (HPCA)}}. \bibinfo{publisher}{IEEE},
  \bibinfo{address}{Piscataway, NJ, USA}, \bibinfo{numpages}{16}~pages.
\newblock
\href{https://doi.org/10.1109/HPCA68181.2026.11408523}{doi:\nolinkurl{10.1109/HPCA68181.2026.11408523}}


\bibitem[Huang et~al\mbox{.}(2025)]%
        {vqtcim}
\bibfield{author}{\bibinfo{person}{Xuchu Huang}, \bibinfo{person}{Haonan Du},
  \bibinfo{person}{Min Zhou}, \bibinfo{person}{Zheyu Yan},
  \bibinfo{person}{Cheng Zhuo}, {and} \bibinfo{person}{Xunzhao Yin}.}
  \bibinfo{year}{2025}\natexlab{}.
\newblock \showarticletitle{{VQT-CiM}: Accelerating Vector Quantization
  Enhanced Transformer with Ferroelectric Compute-in-Memory}. In
  \bibinfo{booktitle}{\emph{2025 62nd ACM/IEEE Design Automation Conference
  (DAC)}}. \bibinfo{publisher}{IEEE}, \bibinfo{address}{Piscataway, NJ, USA},
  \bibinfo{pages}{1--7}.
\newblock
\href{https://doi.org/10.1109/DAC63849.2025.11133264}{doi:\nolinkurl{10.1109/DAC63849.2025.11133264}}


\bibitem[Jiang et~al\mbox{.}(2023)]%
        {mistral}
\bibfield{author}{\bibinfo{person}{Albert~Q. Jiang}, \bibinfo{person}{Alexandre
  Sablayrolles}, \bibinfo{person}{Arthur Mensch}, \bibinfo{person}{Chris
  Bamford}, \bibinfo{person}{Devendra~Singh Chaplot}, \bibinfo{person}{Diego
  de~las Casas}, \bibinfo{person}{Florian Bressand}, \bibinfo{person}{Gianna
  Lengyel}, \bibinfo{person}{Guillaume Lample}, \bibinfo{person}{Lucile
  Saulnier}, \bibinfo{person}{L{\'e}lio {Renard Lavaud}},
  \bibinfo{person}{Marie-Anne Lachaux}, \bibinfo{person}{Pierre Stock},
  \bibinfo{person}{Teven {Le Scao}}, \bibinfo{person}{Thibaut Lavril},
  \bibinfo{person}{Thomas Wang}, \bibinfo{person}{Timoth{\'e}e Lacroix}, {and}
  \bibinfo{person}{William {El Sayed}}.} \bibinfo{year}{2023}\natexlab{}.
\newblock \bibinfo{title}{{Mistral 7B}}.
\newblock \bibinfo{howpublished}{arXiv:2310.06825}.
\newblock
\href{https://doi.org/10.48550/arXiv.2310.06825}{doi:\nolinkurl{10.48550/arXiv.2310.06825}}


\bibitem[Lee et~al\mbox{.}(2020)]%
        {lee}
\bibfield{author}{\bibinfo{person}{Kyeongho Lee}, \bibinfo{person}{Jinho
  Jeong}, \bibinfo{person}{Sungsoo Cheon}, \bibinfo{person}{Woong Choi}, {and}
  \bibinfo{person}{Jongsun Park}.} \bibinfo{year}{2020}\natexlab{}.
\newblock \showarticletitle{Bit Parallel {6T SRAM} In-Memory Computing with
  Reconfigurable Bit-Precision}. In \bibinfo{booktitle}{\emph{57th ACM/IEEE
  Design Automation Conference}}. \bibinfo{publisher}{IEEE},
  \bibinfo{address}{Piscataway, NJ, USA}, \bibinfo{pages}{1--6}.
\newblock
\href{https://doi.org/10.1109/DAC18072.2020.9218567}{doi:\nolinkurl{10.1109/DAC18072.2020.9218567}}


\bibitem[Lin et~al\mbox{.}(2024)]%
        {awq}
\bibfield{author}{\bibinfo{person}{Ji Lin}, \bibinfo{person}{Jiaming Tang},
  \bibinfo{person}{Haotian Tang}, \bibinfo{person}{Shang Yang},
  \bibinfo{person}{Wei-Ming Chen}, \bibinfo{person}{Wei-Chen Wang},
  \bibinfo{person}{Guangxuan Xiao}, \bibinfo{person}{Xingyu Dang},
  \bibinfo{person}{Chuang Gan}, {and} \bibinfo{person}{Song Han}.}
  \bibinfo{year}{2024}\natexlab{}.
\newblock \showarticletitle{{AWQ: Activation-aware Weight Quantization for
  On-Device LLM Compression and Acceleration}}. In
  \bibinfo{booktitle}{\emph{Proceedings of Machine Learning and Systems}},
  Vol.~\bibinfo{volume}{6}. \bibinfo{publisher}{mlsys.org},
  \bibinfo{address}{Santa Clara, CA, USA}, \bibinfo{pages}{87--100}.
\newblock
\urldef\tempurl%
\url{https://mlsys.org/2024/papers/31244b7a-8ac4-5b98-ac6c-4dc5665bc7e3}
\showURL{%
\tempurl}


\bibitem[Liu et~al\mbox{.}(2025)]%
        {vqllm}
\bibfield{author}{\bibinfo{person}{Zihan Liu}, \bibinfo{person}{Xinhao Luo},
  \bibinfo{person}{Junxian Guo}, \bibinfo{person}{Wentao Ni},
  \bibinfo{person}{Yangjie Zhou}, \bibinfo{person}{Yue Guan},
  \bibinfo{person}{Cong Guo}, \bibinfo{person}{Weihao Cui}, \bibinfo{person}{Yu
  Feng}, \bibinfo{person}{Minyi Guo}, \bibinfo{person}{Yuhao Zhu},
  \bibinfo{person}{Minjia Zhang}, \bibinfo{person}{Chen Jin}, {and}
  \bibinfo{person}{Jingwen Leng}.} \bibinfo{year}{2025}\natexlab{}.
\newblock \showarticletitle{{VQ-LLM: High-performance Code Generation for
  Vector Quantization Augmented LLM Inference}}. In
  \bibinfo{booktitle}{\emph{2025 IEEE International Symposium on High
  Performance Computer Architecture (HPCA)}}. \bibinfo{publisher}{IEEE},
  \bibinfo{address}{Piscataway, NJ, USA}, \bibinfo{pages}{1496--1509}.
\newblock
\href{https://doi.org/10.1109/HPCA61900.2025.00112}{doi:\nolinkurl{10.1109/HPCA61900.2025.00112}}


\bibitem[Mo et~al\mbox{.}(2025)]%
        {luttc}
\bibfield{author}{\bibinfo{person}{Zhiwen Mo}, \bibinfo{person}{Lei Wang},
  \bibinfo{person}{Jianyu Wei}, \bibinfo{person}{Zhichen Zeng},
  \bibinfo{person}{Shijie Cao}, \bibinfo{person}{Lingxiao Ma},
  \bibinfo{person}{Naifeng Jing}, \bibinfo{person}{Ting Cao},
  \bibinfo{person}{Jilong Xue}, \bibinfo{person}{Fan Yang}, {and}
  \bibinfo{person}{Mao Yang}.} \bibinfo{year}{2025}\natexlab{}.
\newblock \showarticletitle{{LUT Tensor Core: A Software-Hardware Co-Design for
  LUT-Based Low-Bit LLM Inference}}. In \bibinfo{booktitle}{\emph{Proceedings
  of the 52nd Annual International Symposium on Computer Architecture}}.
  \bibinfo{publisher}{ACM}, \bibinfo{address}{New York, NY, USA},
  \bibinfo{pages}{514--528}.
\newblock
\href{https://doi.org/10.1145/3695053.3731057}{doi:\nolinkurl{10.1145/3695053.3731057}}


\bibitem[Park et~al\mbox{.}(2025)]%
        {codegemm}
\bibfield{author}{\bibinfo{person}{Gunho Park}, \bibinfo{person}{Jeongin Bae},
  \bibinfo{person}{Byeongwook Kim}, \bibinfo{person}{Baeseong Park},
  \bibinfo{person}{Jiwon Ryu}, \bibinfo{person}{Hoseung Kim},
  \bibinfo{person}{Se~Jung Kwon}, {and} \bibinfo{person}{Dongsoo Lee}.}
  \bibinfo{year}{2025}\natexlab{}.
\newblock \showarticletitle{{CodeGEMM}: A Codebook-Centric Approach to
  Efficient {GEMM} in Quantized {LLMs}}. In \bibinfo{booktitle}{\emph{Advances
  in Neural Information Processing Systems}}, Vol.~\bibinfo{volume}{38}.
  \bibinfo{publisher}{Curran Associates, Inc.}, \bibinfo{address}{Red Hook, NY,
  USA}, \bibinfo{pages}{38884--38904}.
\newblock
\href{https://doi.org/10.52202/085713-1161}{doi:\nolinkurl{10.52202/085713-1161}}


\bibitem[Patel et~al\mbox{.}(2024)]%
        {splitwise}
\bibfield{author}{\bibinfo{person}{Pratyush Patel}, \bibinfo{person}{Esha
  Choukse}, \bibinfo{person}{Chaojie Zhang}, \bibinfo{person}{Aashaka Shah},
  \bibinfo{person}{{\'I}{\~n}igo Goiri}, \bibinfo{person}{Saeed Maleki}, {and}
  \bibinfo{person}{Ricardo Bianchini}.} \bibinfo{year}{2024}\natexlab{}.
\newblock \showarticletitle{{Splitwise: Efficient Generative LLM Inference
  Using Phase Splitting}}. In \bibinfo{booktitle}{\emph{2024 ACM/IEEE 51st
  Annual International Symposium on Computer Architecture (ISCA)}}.
  \bibinfo{publisher}{IEEE}, \bibinfo{address}{Piscataway, NJ, USA},
  \bibinfo{pages}{118--132}.
\newblock
\href{https://doi.org/10.1109/ISCA59077.2024.00019}{doi:\nolinkurl{10.1109/ISCA59077.2024.00019}}


\bibitem[Peng et~al\mbox{.}(2019)]%
        {neurosim}
\bibfield{author}{\bibinfo{person}{Xiaochen Peng}, \bibinfo{person}{Shanshi
  Huang}, \bibinfo{person}{Yandong Luo}, \bibinfo{person}{Xiaoyu Sun}, {and}
  \bibinfo{person}{Shimeng Yu}.} \bibinfo{year}{2019}\natexlab{}.
\newblock \showarticletitle{{DNN+NeuroSim}: An End-to-End Benchmarking
  Framework for Compute-in-Memory Accelerators with Versatile Device
  Technologies}. In \bibinfo{booktitle}{\emph{IEEE International Electron
  Devices Meeting}}. \bibinfo{publisher}{IEEE}, \bibinfo{address}{Piscataway,
  NJ, USA}, \bibinfo{pages}{32.5.1--32.5.4}.
\newblock
\href{https://doi.org/10.1109/IEDM19573.2019.8993491}{doi:\nolinkurl{10.1109/IEDM19573.2019.8993491}}


\bibitem[Ramanathan et~al\mbox{.}(2020)]%
        {bfree}
\bibfield{author}{\bibinfo{person}{Akshay~Krishna Ramanathan},
  \bibinfo{person}{Gurpreet~S. Kalsi}, \bibinfo{person}{Srivatsa Srinivasa},
  \bibinfo{person}{Tarun~Makesh Chandran}, \bibinfo{person}{Kamlesh~R. Pillai},
  \bibinfo{person}{Om~J. Omer}, \bibinfo{person}{Vijaykrishnan Narayanan},
  {and} \bibinfo{person}{Sreenivas Subramoney}.}
  \bibinfo{year}{2020}\natexlab{}.
\newblock \showarticletitle{Look-Up Table based Energy Efficient Processing in
  Cache Support for Neural Network Acceleration}. In
  \bibinfo{booktitle}{\emph{2020 53rd Annual IEEE/ACM International Symposium
  on Microarchitecture (MICRO)}}. \bibinfo{publisher}{IEEE},
  \bibinfo{address}{Piscataway, NJ, USA}, \bibinfo{pages}{88--101}.
\newblock
\href{https://doi.org/10.1109/MICRO50266.2020.00020}{doi:\nolinkurl{10.1109/MICRO50266.2020.00020}}


\bibitem[Sarangi and Baas(2021)]%
        {deepscale}
\bibfield{author}{\bibinfo{person}{Satyabrata Sarangi} {and}
  \bibinfo{person}{Bevan~M. Baas}.} \bibinfo{year}{2021}\natexlab{}.
\newblock \showarticletitle{{DeepScaleTool}: A Tool for the Accurate Estimation
  of Technology Scaling in the Deep-Submicron Era}. In
  \bibinfo{booktitle}{\emph{2021 IEEE International Symposium on Circuits and
  Systems (ISCAS)}}. \bibinfo{publisher}{IEEE}, \bibinfo{address}{Piscataway,
  NJ, USA}, \bibinfo{pages}{1--5}.
\newblock
\href{https://doi.org/10.1109/ISCAS51556.2021.9401196}{doi:\nolinkurl{10.1109/ISCAS51556.2021.9401196}}


\bibitem[Shan et~al\mbox{.}(2027)]%
        {vortex}
\bibfield{author}{\bibinfo{person}{Haoxuan Shan}, \bibinfo{person}{Cong Guo},
  \bibinfo{person}{Bowen Duan}, \bibinfo{person}{Chiyue Wei},
  \bibinfo{person}{Feng Cheng}, \bibinfo{person}{Yuzhe Fu},
  \bibinfo{person}{Yintao He}, \bibinfo{person}{Hai Li}, {and}
  \bibinfo{person}{Yiran Chen}.} \bibinfo{year}{2027}\natexlab{}.
\newblock \showarticletitle{{Vortex}: Bridging Extreme Compression and
  Efficient {LLM} Inference}. In \bibinfo{booktitle}{\emph{Proceedings of the
  32nd ACM International Conference on Architectural Support for Programming
  Languages and Operating Systems, Volume 1}}. \bibinfo{publisher}{ACM},
  \bibinfo{address}{New York, NY, USA}, \bibinfo{pages}{1038--1053}.
\newblock
\href{https://doi.org/10.1145/3845814.3850063}{doi:\nolinkurl{10.1145/3845814.3850063}}
\newblock
\shownote{Accepted. Preprint arXiv:2609.12208}.


\bibitem[Simon et~al\mbox{.}(2020)]%
        {blade}
\bibfield{author}{\bibinfo{person}{William~Andrew Simon},
  \bibinfo{person}{Yasir~Mahmood Qureshi}, \bibinfo{person}{Marco Rios},
  \bibinfo{person}{Alexandre Levisse}, \bibinfo{person}{Marina Zapater}, {and}
  \bibinfo{person}{David Atienza}.} \bibinfo{year}{2020}\natexlab{}.
\newblock \showarticletitle{{BLADE: An in-Cache Computing Architecture for Edge
  Devices}}.
\newblock \bibinfo{journal}{\emph{IEEE Trans. Comput.}} \bibinfo{volume}{69},
  \bibinfo{number}{9} (\bibinfo{year}{2020}), \bibinfo{pages}{1349--1363}.
\newblock
\href{https://doi.org/10.1109/TC.2020.2972528}{doi:\nolinkurl{10.1109/TC.2020.2972528}}


\bibitem[Tian et~al\mbox{.}(2026)]%
        {palute}
\bibfield{author}{\bibinfo{person}{Runyang Tian}, \bibinfo{person}{Yanru Chen},
  \bibinfo{person}{Weihong Xu}, {and} \bibinfo{person}{Tajana~{\v S}imuni{\'c}
  Rosing}.} \bibinfo{year}{2026}\natexlab{}.
\newblock \showarticletitle{{PALUTE}: Processing-In-Memory Acceleration via
  Lookup Table for Edge {LLM} Inference}. In
  \bibinfo{booktitle}{\emph{Proceedings of the 2026 IEEE/ACM International
  Symposium on Low Power Electronics and Design}}. \bibinfo{publisher}{ACM},
  \bibinfo{address}{New York, NY, USA}, Article \bibinfo{articleno}{40},
  \bibinfo{numpages}{7}~pages.
\newblock
\href{https://doi.org/10.1145/3816440.3818590}{doi:\nolinkurl{10.1145/3816440.3818590}}


\bibitem[Touvron et~al\mbox{.}(2023)]%
        {llama}
\bibfield{author}{\bibinfo{person}{Hugo Touvron}, \bibinfo{person}{Louis
  Martin}, \bibinfo{person}{Kevin Stone}, \bibinfo{person}{Peter Albert},
  \bibinfo{person}{Amjad Almahairi}, \bibinfo{person}{Yasmine Babaei},
  \bibinfo{person}{Nikolay Bashlykov}, \bibinfo{person}{Soumya Batra},
  \bibinfo{person}{Prajjwal Bhargava}, \bibinfo{person}{Shruti Bhosale},
  \bibinfo{person}{Dan Bikel}, \bibinfo{person}{Lukas Blecher},
  \bibinfo{person}{Cristian {Canton Ferrer}}, \bibinfo{person}{Moya Chen},
  \bibinfo{person}{Guillem Cucurull}, \bibinfo{person}{David Esiobu},
  \bibinfo{person}{Jude Fernandes}, \bibinfo{person}{Jeremy Fu},
  \bibinfo{person}{Wenyin Fu}, \bibinfo{person}{Brian Fuller},
  \bibinfo{person}{Cynthia Gao}, \bibinfo{person}{Vedanuj Goswami},
  \bibinfo{person}{Naman Goyal}, \bibinfo{person}{Anthony Hartshorn},
  \bibinfo{person}{Saghar Hosseini}, \bibinfo{person}{Rui Hou},
  \bibinfo{person}{Hakan Inan}, \bibinfo{person}{Marcin Kardas},
  \bibinfo{person}{Viktor Kerkez}, \bibinfo{person}{Madian Khabsa},
  \bibinfo{person}{Isabel Kloumann}, \bibinfo{person}{Artem Korenev},
  \bibinfo{person}{Punit~Singh Koura}, \bibinfo{person}{Marie-Anne Lachaux},
  \bibinfo{person}{Thibaut Lavril}, \bibinfo{person}{Jenya Lee},
  \bibinfo{person}{Diana Liskovich}, \bibinfo{person}{Yinghai Lu},
  \bibinfo{person}{Yuning Mao}, \bibinfo{person}{Xavier Martinet},
  \bibinfo{person}{Todor Mihaylov}, \bibinfo{person}{Pushkar Mishra},
  \bibinfo{person}{Igor Molybog}, \bibinfo{person}{Yixin Nie},
  \bibinfo{person}{Andrew Poulton}, \bibinfo{person}{Jeremy Reizenstein},
  \bibinfo{person}{Rashi Rungta}, \bibinfo{person}{Kalyan Saladi},
  \bibinfo{person}{Alan Schelten}, \bibinfo{person}{Ruan Silva},
  \bibinfo{person}{Eric~Michael Smith}, \bibinfo{person}{Ranjan Subramanian},
  \bibinfo{person}{Xiaoqing~Ellen Tan}, \bibinfo{person}{Binh Tang},
  \bibinfo{person}{Ross Taylor}, \bibinfo{person}{Adina Williams},
  \bibinfo{person}{Jian~Xiang Kuan}, \bibinfo{person}{Puxin Xu},
  \bibinfo{person}{Zheng Yan}, \bibinfo{person}{Iliyan Zarov},
  \bibinfo{person}{Yuchen Zhang}, \bibinfo{person}{Angela Fan},
  \bibinfo{person}{Melanie Kambadur}, \bibinfo{person}{Sharan Narang},
  \bibinfo{person}{Aurelien Rodriguez}, \bibinfo{person}{Robert Stojnic},
  \bibinfo{person}{Sergey Edunov}, {and} \bibinfo{person}{Thomas Scialom}.}
  \bibinfo{year}{2023}\natexlab{}.
\newblock \bibinfo{title}{{Llama 2: Open Foundation and Fine-Tuned Chat
  Models}}.
\newblock \bibinfo{howpublished}{arXiv:2307.09288}.
\newblock
\href{https://doi.org/10.48550/arXiv.2307.09288}{doi:\nolinkurl{10.48550/arXiv.2307.09288}}


\bibitem[Wang et~al\mbox{.}(2026)]%
        {vqacc}
\bibfield{author}{\bibinfo{person}{Hao Wang}, \bibinfo{person}{Yang Shi},
  \bibinfo{person}{Jiageng Shi}, \bibinfo{person}{Qiuran Li}, {and}
  \bibinfo{person}{Yaohua Wang}.} \bibinfo{year}{2026}\natexlab{}.
\newblock \bibinfo{title}{Exploring the Potential of Ultra-Low-Bit Inference on
  {LLM} Accelerators}.
\newblock \bibinfo{howpublished}{arXiv:2611.27561}.
\newblock
\href{https://doi.org/10.48550/arXiv.2611.27561}{doi:\nolinkurl{10.48550/arXiv.2611.27561}}


\bibitem[Wei et~al\mbox{.}(2025)]%
        {tmac}
\bibfield{author}{\bibinfo{person}{Jianyu Wei}, \bibinfo{person}{Shijie Cao},
  \bibinfo{person}{Ting Cao}, \bibinfo{person}{Lingxiao Ma},
  \bibinfo{person}{Lei Wang}, \bibinfo{person}{Yanyong Zhang}, {and}
  \bibinfo{person}{Mao Yang}.} \bibinfo{year}{2025}\natexlab{}.
\newblock \showarticletitle{{T-MAC: CPU Renaissance via Table Lookup for
  Low-Bit LLM Deployment on Edge}}. In \bibinfo{booktitle}{\emph{Proceedings of
  the Twentieth European Conference on Computer Systems}}.
  \bibinfo{publisher}{ACM}, \bibinfo{address}{New York, NY, USA},
  \bibinfo{pages}{278--292}.
\newblock
\href{https://doi.org/10.1145/3689031.3696099}{doi:\nolinkurl{10.1145/3689031.3696099}}


\bibitem[Wolf and Glaser(2013)]%
        {yosys}
\bibfield{author}{\bibinfo{person}{Clifford Wolf} {and} \bibinfo{person}{Johann
  Glaser}.} \bibinfo{year}{2013}\natexlab{}.
\newblock \showarticletitle{{Yosys -- A Free Verilog Synthesis Suite}}. In
  \bibinfo{booktitle}{\emph{Austrochip Workshop on Microelectronics}}.
  \bibinfo{publisher}{Institut f{\"u}r Integrierte Schaltungen},
  \bibinfo{address}{Linz, Austria}, \bibinfo{pages}{47--52}.
\newblock
\urldef\tempurl%
\url{https://research.jku.at/de/publications/yosys-a-free-verilog-synthesis-suite/}
\showURL{%
\tempurl}


\bibitem[Wu et~al\mbox{.}(2019)]%
        {accelergy}
\bibfield{author}{\bibinfo{person}{Yannan~N. Wu}, \bibinfo{person}{Joel~S.
  Emer}, {and} \bibinfo{person}{Vivienne Sze}.}
  \bibinfo{year}{2019}\natexlab{}.
\newblock \showarticletitle{{Accelergy}: An Architecture-Level Energy
  Estimation Methodology for Accelerator Designs}. In
  \bibinfo{booktitle}{\emph{IEEE/ACM International Conference on Computer-Aided
  Design}}. \bibinfo{publisher}{IEEE}, \bibinfo{address}{Piscataway, NJ, USA},
  \bibinfo{pages}{1--8}.
\newblock
\href{https://doi.org/10.1109/ICCAD45719.2019.8942149}{doi:\nolinkurl{10.1109/ICCAD45719.2019.8942149}}


\bibitem[Yubeaton et~al\mbox{.}(2025)]%
        {huff}
\bibfield{author}{\bibinfo{person}{Patrick Yubeaton}, \bibinfo{person}{Tareq
  Mahmoud}, \bibinfo{person}{Shehab Naga}, \bibinfo{person}{Pooria Taheri},
  \bibinfo{person}{Tianhua Xia}, \bibinfo{person}{Arun George},
  \bibinfo{person}{Yasmein Khalil}, \bibinfo{person}{Sai~Qian Zhang},
  \bibinfo{person}{Siddharth Joshi}, \bibinfo{person}{Chinmay Hegde}, {and}
  \bibinfo{person}{Siddharth Garg}.} \bibinfo{year}{2025}\natexlab{}.
\newblock \bibinfo{title}{{Huff-LLM: End-to-End Lossless Compression for
  Efficient LLM Inference}}.
\newblock \bibinfo{howpublished}{arXiv:2502.00922}.
\newblock
\href{https://doi.org/10.48550/arXiv.2502.00922}{doi:\nolinkurl{10.48550/arXiv.2502.00922}}


\bibitem[Zhang et~al\mbox{.}(2025)]%
        {sail}
\bibfield{author}{\bibinfo{person}{Jingyao Zhang}, \bibinfo{person}{Jaewoo
  Park}, \bibinfo{person}{Jongeun Lee}, {and} \bibinfo{person}{Elaheh
  Sadredini}.} \bibinfo{year}{2025}\natexlab{}.
\newblock \bibinfo{title}{{SAIL}: {SRAM}-Accelerated {LLM} Inference System
  with Lookup-Table-based {GEMV}}.
\newblock \bibinfo{howpublished}{arXiv:2509.25853}.
\newblock
\href{https://doi.org/10.48550/arXiv.2509.25853}{doi:\nolinkurl{10.48550/arXiv.2509.25853}}


\end{thebibliography}
